\documentclass[aps,pre,twocolumn,superscriptaddress]{revtex4-2}
\usepackage{amsmath,amssymb,amsfonts,bm,graphicx}
\usepackage{orcidlink}
\usepackage{xcolor} 
\usepackage{microtype}
\usepackage{amsthm}
\usepackage{csquotes}
\usepackage{hyperref}
\hypersetup{
  colorlinks=true,
  linkcolor=blue,
  citecolor=blue,
  urlcolor=blue,
  filecolor=blue
}
\newcommand{\dd}{\mathop{}\!\mathrm{d}}
\DeclareMathOperator{\Tr}{Tr}

\providecommand{\doi}[1]{\href{https://doi.org/#1}{doi: #1}}

\begin{document}

\title{Spectral tunability and measurement-fueled work extraction in a sinusoidally modulated quantum well}

\author{Tunde Joseph Osunmusanmi}
\email{tunde.josunmusanmi@ku.ac.ae}
\affiliation{College of Computing and Mathematical Sciences, Department of Applied Mathematics and Sciences, Khalifa University of Science and Technology, 127788, Abu Dhabi, United Arab Emirates}

\author{Rahma Reda Mohamed}
\email{100069078@ku.ac.ae}
\affiliation{College of Engineering and Physical Sciences, Department of Physics, Khalifa University of Science and Technology, 127788, Abu Dhabi, United Arab Emirates}

\author{Berihu Teklu\orcidlink{0000-0001-9280-533X}}
\email{berihu.gebrehiwot@ku.ac.ae}
\affiliation{College of Computing and Mathematical Sciences, Department of Applied Mathematics and Sciences, Khalifa University of Science and Technology, 127788, Abu Dhabi, United Arab Emirates}

\begin{abstract}
We address the spectral control of measurement-fueled work extraction for a particle in a hard-walled well with a sinusoidally modulated bottom, which serves as the working medium of a single-bath, measurement-driven quantum engine. A sparse Dirichlet-basis representation treats arbitrary integer spatial frequencies $k$ and reduces to the Mathieu recurrence for $k=1$. Using the exact complete-space energy injected by a nonselective Gaussian position measurement as an independent benchmark, we write the quasistatic efficiency as a positive, measurement-weighted average of pairwise gap ratios. This identifies the transitions that govern the conversion and provides a necessary and sufficient criterion for comparison with a uniformly rescaled spectrum. At fixed bath temperature, a constrained grid search over the modulation strengths, the spatial mode, and the measurement resolution selects the second spatial mode, with efficiency $0.709$. When the potential amplitude, mass, well width, temperature, and measurement resolution are matched across modes, the second mode again performs best, with efficiency $0.816$ against $0.782$ and $0.598$ for the first and third modes, whereas at this measurement resolution the fourth mode consumes work because its two interior minima produce a nearly degenerate ground doublet; a sharper measurement that resolves the two minima restores engine operation. Coherent finite-time simulations with smooth ramps approach the exact sudden limit of zero work as $\tau^2$, show strong work consumption at intermediate ramp durations, and identify the second mode as the fastest to enter the engine regime and the closest to its quasistatic value there. The results concern an ideal working medium with instantaneous measurement and complete rethermalization, and exclude apparatus and control-hardware costs.
\end{abstract}


\maketitle

\section{Introduction}
A nonselective quantum measurement can inject energy through measurement backaction without coupling the working medium to a second thermal reservoir. This observation underlies single-temperature measurement-driven engines and related measurement-fueled protocols \cite{Yi2017PRE,Ding2018PRE,Elouard2017PRL,Elouard2018PRL,Seah2020PRL,Bresque2021PRL}. Generalized and incompatible measurements have also been investigated experimentally and theoretically as controllable energetic resources \cite{Lisboa2022PRA,Manikandan2022PRE,Wang2022PRResearch}. Related work has examined optimal work extraction from quantum measurements and correlations, ergotropic effects in measurement-fueled engines, finite-duration limitations, and bounds on measurement-engine performance \cite{Manzano2018PRL,JakharJohal2026PRE,YiKim2026PRA,Perna2024PRE}. Recent circuit experiments further demonstrate that measurement-fueled operation can be implemented as microwave amplification \cite{Dassonneville2026PRResearch}.

More broadly, experiments and theory have established quantum-engine operation in atomic-collision, exceptional-point, ultracold-gas, and superconducting-circuit platforms \cite{Bouton2021NatCommun,Zhang2022NatCommun,Koch2023Nature,Uusnakki2026NatCommun}. Many-body spectral structure and interactions can materially alter engine performance, as shown for critical working media and long-range interacting systems \cite{Fogarty2021QST,Solfanelli2023NJP}. These results motivate the present emphasis on spectral engineering. The injected measurement energy alone does not determine the cycle work: work extraction depends on how the measurement-induced population redistribution correlates with the parameter dependence of individual energy levels. A useful model should therefore allow nonuniform, controllable deformation of its low-energy spectrum while remaining sufficiently simple for reliable numerical and analytical checks.

The infinite well with a sinusoidally modulated bottom provides such a testbed. Its hard-wall domain remains fixed while the modulation strength and spatial frequency alter the eigenenergies and eigenstates. Alhaidari and Bahlouli introduced this potential within the tridiagonal representation approach (TRA) and analyzed its spectral recurrence \cite{AlhaidariBahlouli2008}. The TRA is related to the $J$-matrix program and Jacobi-operator methods, in which a wave operator represented in a square-integrable basis generates a sparse recurrence structure \cite{HellerYamani1974a,HellerYamani1974b,IsmailKoelink2011,IsmailKoelink2012}. Later accounts summarize and develop the TRA framework in quantum mechanics \cite{Alhaidari2017,AlhaidariBahlouli2019}. The approach has been applied to scattering, orthogonal-polynomial quantum systems, and the design of prescribed energy spectra \cite{AlhaidariTaiwo2025JMatrix,T.J. Taiwo 2018,T.J Taiwo 2019,Alhaidari 2023,Alhaidari 2021,T.J.Taiwo 2020}. Here, we use the model not to propose a new solvable potential but to ask how its level-dependent spectral response controls the conversion of a fixed measurement-energy input into work.

Alhaidari and Bahlouli \cite{AlhaidariBahlouli2008} obtained, within the TRA, the potential
\begin{equation}
    V\left( x \right)=\frac{k^{2}\lambda^2}{2}\left( \frac{A}{\cos^{2}(\frac{k}{2}\lambda x)}+\frac{B}{\sin^{2}(\frac{k}{2}\lambda x)}+C \cos(k\lambda x)\right)
\label{eq:1}
\end{equation}
for $0<x<L$, where $\lambda=\pi/L$ has dimensions of inverse length. In this convention, $C$ has dimensions $\hbar^2/m$, so that $q=2mC/\hbar^2$ is dimensionless. Numerical values are quoted in units with $\hbar=m=L=1$; energies and inverse temperatures are therefore reported in the corresponding energy and inverse-energy units, while the dimensionless measurement resolution is $\sigma/L$. The first two terms form the trigonometric Pöschl--Teller potential, while the last term introduces a sinusoidal deformation. The resulting spectral problem is amenable to a basis representation, but for general $k$, its eigenvalues are obtained numerically rather than in elementary closed form.

Of particular interest is the special case
\begin{equation}
    A = B = 0
\label{eq:2}
\end{equation}
for which the potential reduces to an infinite square well with a sinusoidally varying bottom,
\begin{equation}
V(x)=
\begin{cases}
\dfrac{Ck^2\lambda^{2}}{2}\cos(k\lambda x), & 0<x<L, \\[2mm]
\infty, & x\leq 0 \ \text{or}\ x\geq L,
\end{cases}
\qquad
\lambda=\frac{\pi}{L}.
\label{eq:3}
\end{equation}
The limit $C\to0$ gives the ordinary infinite-well spectrum, $E_n^{(0)}=\hbar^2\pi^2n^2/(2mL^2)$ for $n=1,2,\ldots$, independently of $k$. For $C\neq0$, $C$ controls the modulation strength, whereas the integer $k$ changes both its spatial frequency and, under the convention in Eq.~\eqref{eq:3}, its physical amplitude through the factor $k^2$. Comparisons at fixed $C$ therefore combine frequency and amplitude effects; we retain this qualification when interpreting the $k$ dependence below.

The established ingredients are the sinusoidal well~\cite{AlhaidariBahlouli2008}, the Gaussian measurement-driven cycle, and its potential-independent energy input~\cite{Yi2017PRE,Ding2018PRE}. Our contribution is a parameter-resolved analysis of nonuniform spectral conversion, organized by a pairwise gap criterion, an equal-amplitude comparison of different spatial modulations, and explicit coherent finite-time cycles. The sparse matrix is an exact operator representation before truncation, rather than a new special-function solution. Its boundary term is retained when constructing the connected sectors. The measurement-energy identity is rederived for verification, not claimed as new.

Inside the interval $0<x<L$, the time-independent Schrödinger equation is
\begin{equation}
    \frac{-\hbar^2 }{2m}\frac{d^2\psi}{dx^2}+\frac{Ck^2\lambda^2}{2}\cos(k\lambda x)\psi(x)=E\psi(x)
    \label{eq:4}
\end{equation}
subject to $\psi(0)=\psi(L)=0$. Section~\ref{sec:related} places the present work in the context of quantum heat engines and measurement-fueled cycles. Section~\ref{standard Mathieu} establishes the $k=1$ Mathieu reduction, derives the exact sparse sine-basis representation for arbitrary positive integer $k$, and describes how the spectrum responds to the modulation. Section~\ref{Convergence  Test} tests convergence with respect to the Hilbert-space cutoff. Section~\ref{Thermodynamic Cycles} formulates the four-stroke cycle, distinguishes complete-space identities from finite-cutoff estimates, and derives the pairwise gap criterion. Section~\ref{Results and Analysis} presents the thermodynamic results: the strong-measurement sweep, the constrained search, the equal-amplitude comparison, coherent finite-time cycles, and an experimentally plausible parameterization. Section~\ref{Conclusion and Discussion} summarizes our conclusions.

\begin{figure}
    \centering
    \includegraphics[width=\columnwidth]{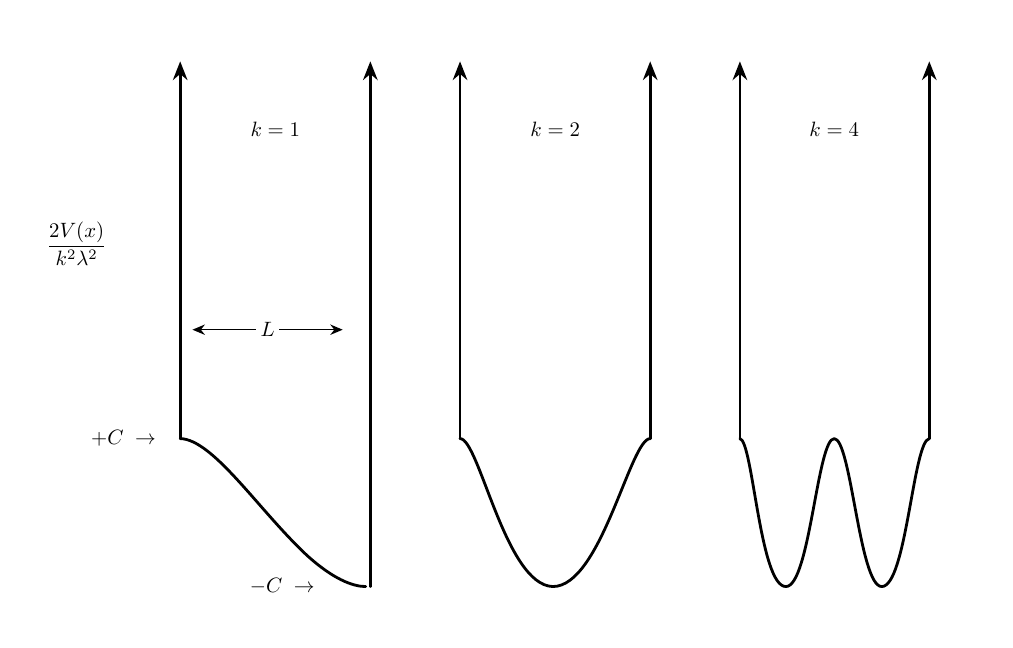}
    \caption{Schematic illustration of the infinite potential well with a sinusoidal bottom for $k=1$, $2$, and $4$. The parameter $ k$ controls the spatial frequency of the sinusoidal deformation, whereas $C$ determines its amplitude. The particle remains confined by infinitely high potential walls at $x=0$ and $x=L$.}
    \label{fig:Potential Function}
\end{figure}

\section{Related work}
\label{sec:related}

\paragraph{Quantum heat engines and their working media.}
Quantum thermodynamic cycles in which a quantum system acts as the working medium have been formulated in general terms~\cite{Quan2007PRE} and reviewed from several viewpoints~\cite{Kosloff2013Entropy,Vinjanampathy2016CP,Kosloff2017Entropy,Myers2022AVS,Campbell2026QST}. A particle in a one-dimensional infinite well was among the first working media analysed, in a quantum analogue of the Carnot cycle whose work strokes move the walls~\cite{Bender2000JPA}. The harmonic oscillator has since become the reference analytically tractable medium~\cite{Rezek2006NJP,Kosloff2017Entropy}; a single-ion realization was proposed~\cite{Abah2012PRL} and subsequently demonstrated~\cite{Rossnagel2016Science}. In all of these the working medium is characterized by how its spectrum responds to the control parameter. Here the control is a local potential at fixed domain, so the wall positions, and with them the measurement energy, remain unchanged.

\paragraph{Measurement as fuel.}
In measurement-fueled engines the energy change produced by a measurement replaces heat drawn from a hot bath. Feedback-based designs extract this energy using the measurement outcome~\cite{Elouard2017PRL,Elouard2018PRL,Mohammady2017NJP}, and Elouard and Jordan proposed engines powered entirely by position-resolving measurements of a particle~\cite{Elouard2018PRL}. Feedback-free, single-temperature engines instead embed a nonselective measurement in an Otto-type cycle~\cite{Yi2017PRE,Ding2018PRE}, the scheme adopted here. Measurements have likewise been used to fuel refrigerators~\cite{Buffoni2019PRL} and two-ion heat machines~\cite{Chand2017PRE}, and their role in quantum engines has been connected to foundational questions about measurement~\cite{Jordan2020QSMF}. In the present work the measurement input is fixed exactly and independently of the medium, so that differences in performance can be attributed entirely to the spectral response of the working medium.

\paragraph{Finite-time operation.}
When the work strokes are not quasistatic, nonadiabatic transitions generate coherences between energy levels and extra work is consumed, an effect described as quantum friction~\cite{Rezek2006NJP,Kosloff2013Entropy} and quantified through the irreversible work and inner friction of the driven system~\cite{Plastina2014PRL}. Shortcuts to adiabaticity can suppress these losses~\cite{delCampo2014SciRep,GueryOdelin2019RMP}, and finite-time unitary strokes have also been examined for measurement-based Otto engines with coupled spins~\cite{PurkaitBiswas2023PRE}. The finite-time cycles of Sec.~\ref{sec:finitecycles} display the same friction-dominated regime at intermediate ramp durations.

\paragraph{Platforms.}
Box-shaped optical traps now confine ultracold atoms in nearly uniform potentials whose shape can be programmed~\cite{Gaunt2013PRL,Navon2021NatPhys}, which makes the modulated well of Eq.~\eqref{eq:3} a realistic target for emulation alongside the semiconductor and circuit platforms discussed in Sec.~\ref{sec:experiment}.

\section{Spectral formulation}
\label{standard Mathieu}
\subsection{Transformation to Standard Mathieu Equation}
For $k=1$, the substitution $z=\lambda x/2$ gives $d^2/dx^2=(\lambda^2/4)d^2/dz^2$, and Eq.~\eqref{eq:4} becomes
\begin{equation}
    \frac{d^{2}\psi}{dz^{2}}+\left[\frac{8mE}{\hbar ^{2}\lambda^{2}} -\frac{4mC}{\hbar ^{2}}\cos(2z)\right]\psi=0
    \label{eq:5}
\end{equation}
for $0<z<\frac{\pi}{2}$ such that $\psi (0)=0$ and $\psi(\pi/2)=0$. Equation~\eqref{eq:5} has the form of the Mathieu equation \cite{McLachlan 1947,MeixnerSchafke1954,Magnus 1966,DLMF}
\begin{equation}
    \frac{d^{2}Y}{dz^{2}}+\left[a-2q\cos(2z)\right]Y=0
    \label{eq:6}
\end{equation}
which has two families of independent
solutions, namely the even $ce_{n}(z,q)$ and the odd $se_{n}(z,q)$ Mathieu functions,
\begin{equation}
Y_{n}(z)=
\begin{cases}
ce_{n}(z,q), & n=0,1,2,.. \\[2mm]
se_{n}(z,q), & n=1,2,3,...,
\end{cases}
\label{eq:7}
\end{equation}
Solutions of Eq.~\eqref{eq:6} that are periodic with period $\pi$ or $2\pi$ (the Floquet periodicity condition) exist only for discrete values of $a$, the characteristic values of the equation. For $ce_{n}(z,q)$, these
eigenvalues are generally denoted as $a_{n}(q)$, while for $se_{n}(z,q)$, they are represented as $b_{n}(q)$. According to Sturm–Liouville theory \cite{McLachlan 1947}, the eigenvalues form an infinite set of countable real values that have the property $a_{0}<b_{1}<a_{1}<b_{2}....$. Each function $ce_{n}(z,q)$ and $se_{n}(z,q)$ is associated with an eigenvalue $a_{n}$ or $b_{n}$ that depends on $q$. As $q\to 0$, $ce_{n}(z,q)$ and $se_{n}(z,q)$ reduce to the trigonometric functions $\cos nz$ and $\sin nz$. The parity, periodicity, and normalization of the Mathieu functions are the same as their trigonometric counterparts, as shown in Table ~\ref{tab:mathieu_symmetry}. That is,
$ce_{n}(z,q)$ is even and $se_{n}(z,q)$ is odd, and they have period $\pi$ when $n$ is even or period $2\pi$ when $n$ is odd.

\begin{table*}[t]
\caption{\label{tab:mathieu_symmetry}
Periodicity, parity, and parameter-reflection properties of the
Mathieu functions, where $r=0,1,2,\ldots$.}
\centering
\begin{tabular}{ccccc}
\hline
Function
&
Period
&
\shortstack{Parity about\\$z=0$}
&
\shortstack{Parity about\\$z=\pi/2$}
&
Transformation for negative $q$
\\
\hline
$\mathrm{ce}_{2r}(z;q)$
&
$\pi$
&
Even
&
Even
&
$\mathrm{ce}_{2r}(z;-q)
 =(-1)^r\mathrm{ce}_{2r}
 \left(\frac{\pi}{2}-z;q\right)$
\\[2pt]

$\mathrm{ce}_{2r+1}(z;q)$
&
$2\pi$
&
Even
&
Odd
&
$\mathrm{ce}_{2r+1}(z;-q)
 =(-1)^r\mathrm{se}_{2r+1}
 \left(\frac{\pi}{2}-z;q\right)$
\\[2pt]

$\mathrm{se}_{2r+2}(z;q)$
&
$\pi$
&
Odd
&
Odd
&
$\mathrm{se}_{2r+2}(z;-q)
 =(-1)^r\mathrm{se}_{2r+2}
 \left(\frac{\pi}{2}-z;q\right)$
\\[2pt]

$\mathrm{se}_{2r+1}(z;q)$
&
$2\pi$
&
Odd
&
Even
&
$\mathrm{se}_{2r+1}(z;-q)
 =(-1)^r\mathrm{ce}_{2r+1}
 \left(\frac{\pi}{2}-z;q\right)$\\
\hline
\end{tabular}
\end{table*}

So, from Eq.~\eqref{eq:5}, we have the parameter definitions 
\begin{equation}
  b=\frac{8mE}{\hbar ^{2}\lambda^{2}},  \qquad q=\frac{2mC}{\hbar ^{2}}
  \label{eq:8}
\end{equation}
since the boundary condition demands that $\psi(0)=0$ and $\psi(\pi/2)=0$, performing two odd reflections about $0$ and $\pi/2$, produces a function with period $\pi$:
\begin{equation}
    \psi(z+\pi)=\psi(z)
    \label{eq:9}
\end{equation}
because $\psi(-z)=-\psi(z)$. Therefore, the required solution is proportional to the even index sine Mathieu function $\psi_{r}\left( z \right)\propto se_{2r}\left( z,q \right)$. Therefore, the corresponding normalized wavefunction becomes
\begin{equation}
    \psi_{r}\left( x \right)=N_{r}se_{2r}\left( \frac{\pi x}{2L},\frac{2mC}{\hbar ^{2}}\right)
    \qquad r=1,2,3,..
    \label{eq:10}
\end{equation}
with corresponding characteristic (or eigenvalues) values $b=b_{2r}(q)$ and where $N_{r}$ is the normalization factor given as 
\begin{equation}
   N^{-2}_{r}=\int_{0}^{L}|se_{2r}\left( \frac{\pi x}{2L},\frac{2mC}{\hbar ^{2}}\right)|^{2}dx
   \label{eq:11}
\end{equation}
 Hence, the semi-analytical energy spectrum is
 \begin{equation}
     E_{r}=\frac{\hbar ^2\pi^2}{8mL^{2}}b_{2r}\left( \frac{2mC}{\hbar ^{2}} \right) \qquad r=1,2,3,..,
     \label{eq:12}
 \end{equation}
To determine the characteristic values $b=b_{2r}(q)$, we use the definition of the Fourier series representation \cite{DLMF} of $se_{2r}\left( z,q \right)$     
\begin{equation}
    \mathrm{se}_{2r}(z,q)=\sum_{\ell=1}^{\infty}B_{2\ell}^{(r)}(q)\sin(2\ell z)
    \label{eq:13}
\end{equation}
where $r$ labels the eigenfunction and $\ell$ labels its Fourier harmonics. Substitution into Eq.~\eqref{eq:5} and comparison of equal sine harmonics gives
\begin{equation}
    \left[b-(2\ell)^2\right]B_{2\ell}^{(r)}-q\left(B_{2\ell-2}^{(r)}+B_{2\ell+2}^{(r)}\right)=0,\qquad \ell=1,2,\ldots,
    \label{eq:14}
\end{equation}
where $B_{0}^{(r)}=0$. Equivalently, the Fourier coefficient vector satisfies a matrix eigenvalue equation 
\begin{equation}
\left(
\begin{array}{ccccc}
4 & q & 0 & 0 & \cdots \\
q & 16 & q & 0 & \cdots \\
0 & q & 36 & q & \cdots \\
0 & 0 & q & 64 & \cdots \\
\vdots & \vdots & \vdots & \vdots & \ddots
\end{array}
\right)
\left(
\begin{array}{c}
B_{2} \\
B_{4} \\
B_{6} \\
B_{8} \\
\vdots
\end{array}
\right)
=
b
\left(
\begin{array}{c}
B_{2} \\
B_{4} \\
B_{6} \\
B_{8} \\
\vdots
\end{array}
\right).
\label{eq:15}
\end{equation}
The infinite Mathieu matrix element is therefore denoted as 
\begin{equation}
M(q)=
\begin{pmatrix}
4  & q  & 0  & 0  & \cdots \\
q  & 16 & q  & 0  & \cdots \\
0  & q  & 36 & q  & \cdots \\
0  & 0  & q  & 64 & \ddots \\
\vdots & \vdots & \vdots & \ddots & \ddots
\end{pmatrix}.
\label{eq:16}
\end{equation}
The elements are $M_{nm}(q)=4n^2\delta_{nm}+q(\delta_{n,m+1}+\delta_{n,m-1})$ for $n,m=1,2,\ldots$. This is the tridiagonal form corresponding to Eq.~(3.12) of Ref.~\cite{AlhaidariBahlouli2008} at $k=1$. A nonzero coefficient vector requires $\det[M(q)-bI]=0$, giving the characteristic values $b_{2r}(q)$. In practice, these values are approximated by diagonalizing an $N\times N$ truncation, and by increasing $N$ until the retained eigenvalues meet a declared tolerance.

A simple confirmation of this approach can be deduced by taking $C=0$, which implies that $q=0$. As above, $\psi_{r}\left( z \right)= se_{2r}\left( z,0 \right)=\sin (2rz)$ for $r=1,2,3,..$. So, from Eq.~\eqref{eq:14} or Eq.~\eqref{eq:16}, we have $b=b_{2r}(0)=(2r)^2$ which gives $b=4$ when $r = 1$. Therefore, the corresponding ground state (without normalization) and energy spectrum will be $\psi_{1}(x) =\sin (\frac{\pi x}{L})$ and $E_{1}=\frac{\hbar ^{2}\pi^{2}}{2mL^{2}}$, which are the properties of the ordinary infinite square well potential function. In summary, we have the normalized wavefunction as 
\begin{equation}
    \psi_{r}(x)=N_{r}\,\mathrm{se}_{2r}\!\left( \frac{\pi x}{2L},\frac{2mC}{\hbar^2}\right)=N_{r}\sum_{\ell=1}^{\infty }B_{2\ell}^{(r)}\sin\left( \frac{\ell\pi x}{L} \right)
    \label{eq:17}
\end{equation}
for $r=1,2,3,..$ when $k=1$. This also shows that the Mathieu-Fourier series method and the Tridiagonal representation approach are essentially two descriptions of the same spectral problem. In TRA \cite{AlhaidariBahlouli2008}, the wavefunction was defined as the form 
\begin{equation}
    \psi(x)=\sum_{n=0}^{\infty}f_{n}(E)\sin\left( \frac{(n+1)\pi x}{L}\right)
    \label{eq:18}
\end{equation}
where the coefficients $f_n(E)$ satisfy a three-term recurrence. After the index conventions are aligned, this is the Mathieu--Fourier recurrence for $k=1$. The boundary conditions at $z=0$ and $z=\pi/2$ select only the $\pi$-periodic odd sector $\mathrm{se}_{2r}$, not the whole odd-index Mathieu sector. For $k>1$, the transformed interval is $0<z<k\pi/2$; the Dirichlet basis below enforces both hard-wall conditions and yields the sparse, generally nontridiagonal coupling rule in Eq.~\eqref{eq:23}.

\subsection{Dirichlet basis and sparse spectral matrix}
\label{Section B}
Here, we consider the case where $k\ge 1$. Using $z=\frac{k\lambda x}{2}$ gives $\frac{d^2}{dx^{2}}=\frac{k^2 \lambda^2}{4}\frac{d^2}{dz^{2}}$. In this case, Eq.~\eqref{eq:4} becomes 

\begin{equation}
    \frac{d^{2}\psi}{dz^{2}}+\left[\frac{8mE}{\hbar ^{2}\lambda^{2}k^2} -\frac{4mC}{\hbar ^{2}}\cos(2z)\right]\psi=0
    \label{eq:19}
\end{equation}
with boundary condition $0<z<\frac{k\pi}{2}$ such that $\psi (0)=0$ and $\psi(k\pi/2)=0$. Compared to Eq.~\eqref{eq:5}, the parameter definitions become
\begin{equation}
  b=\frac{8mE}{\hbar ^{2}\lambda^{2}k^2},  \qquad q=\frac{2mC}{\hbar ^{2}}
  \label{eq:20}
\end{equation}
Due to the boundary condition, we write the wavefunction as 
\begin{equation}
    \psi\left( z \right)=\sum_{n=1}^{\infty}c_{n}u_{n}^{k}\left( z \right)
    \label{eq:21}
\end{equation}
where $u_{n}^{k}\left( z \right)=\sqrt{\frac{4}{k\pi}}\sin\left( \frac{2nz}{k} \right)$ is an orthonormal Dirichlet basis satisfying the boundary condition such that $u_{n}^{k}\left( 0 \right)=0$ and $u_{n}^{k}\left( \frac{k\pi}{2} \right)=\sqrt{\frac{4}{k\pi}}\sin\left(n\pi\right)=0
$ for $n=1,2,3,..$
So from Eq.~\eqref{eq:19}, the generalized Mathieu matrix eigenvalue equation is
\begin{equation}
    \sum_{n=1}^{\infty}[M^{k}_{mn}(q)-b\delta_{mn}]c_{n}=0
    \label{eq:22}
\end{equation}
where 
\begin{equation*}
2q\langle u_m^k|\cos(2z)|u_n^k\rangle
=q\left(\delta_{|m-n|,k}-\delta_{m+n,k}\right),
\end{equation*}
and therefore
\begin{equation}
M^k_{mn}(q)=\left(\frac{2n}{k}\right)^2\delta_{mn}
+q\left(\delta_{|m-n|,k}-\delta_{m+n,k}\right).
\label{eq:23}
\end{equation}
The term $-q\delta_{m+n,k}$ is essential: it is a boundary-reflection contribution generated by the product-to-sum identity. It modifies a finite number of low-index matrix elements (for example, the $m=n=1$ diagonal element when $k=2$). Thus, the matrix cannot generally be described solely as an $n\leftrightarrow n\pm k$ hopping matrix. 
The bulk preserves residues modulo $k$, but the boundary term couples complementary residues $s$ and $k-s$. The full connected sectors must therefore include both classes; for $k=3$, indices 1 and 2 are directly coupled. The zero-residue sector, and the $k/2$ sector when $k$ is even, are self-complementary. Only these fully connected sectors can be diagonalized independently.
 Equation~\eqref{eq:23} is the exact Galerkin representation of the Dirichlet Hamiltonian; the designation ``generalized Mathieu matrix'' is descriptive and is not intended to imply a new family of characteristic functions.
The quantization condition is $\det[M^k-bI]=0$. For $k=1$, Eq.~\eqref{eq:23} reduces to the tridiagonal matrix of Eq.~\eqref{eq:16}. For general $k$, the bulk coupling preserves the residue of $n$ modulo $k$, so the basis can be reordered into sparse sectors before their eigenvalues are merged. The finite term $-q\delta_{m+n,k}$ modifies the lowest entries and must be retained. Numerical adequacy cannot be inferred from the heuristic condition $N\gg k$ alone; convergence must be demonstrated for every $k$, coupling range, and spectral window used in the thermodynamic calculation.

Let $\mathfrak{b}_{j}^{(k)}(q)$ denote the $j$th ordered eigenvalue of the infinite matrix $M^k(q)$. We use a fraktur symbol to avoid confusion with the inverse temperature $\beta$. For an $N\times N$ truncation, let $b_{j,N}^{(k)}(q)$ denote the corresponding ordered eigenvalue of $M_N^k(q)$. The finite-basis energy is
\begin{equation}
E_{j,N}^{(k)}(C)=\frac{\hbar^2k^2\lambda^2}{8m}
b_{j,N}^{(k)}\!\left(q\right),
\qquad q=\frac{2mC}{\hbar^2},\quad j=1,\ldots,N.
\label{eq:24}
\end{equation}
For each fixed $j$, $b_{j,N}^{(k)}(q)\to\mathfrak{b}_{j}^{(k)}(q)$ as $N\to\infty$. A reliable convergence criterion is $|b_{j,N+\Delta N}^{(k)}(q)-b_{j,N}^{(k)}(q)|<\varepsilon_b$ for a prescribed dimensionless tolerance $\varepsilon_b$. In the free-well limit $C=q=0$, Eq.~\eqref{eq:23} gives $\mathfrak{b}_{j}^{(k)}(0)=4j^2/k^2$. And when $k=1$, Eq.~\eqref{eq:24} converges to $E_j=\hbar^2\pi^2j^2/(2mL^2)$. Because the interval $0<z<k\pi/2$ and the free-well eigenvalues $4j^2/k^2$ both depend on $k$, the characteristic values $b_{2r}(q)$ of Sec.~\ref{standard Mathieu} apply only to $k=1$.
We confirm the above analysis by comparing it with the work done in \cite{AlhaidariBahlouli2008}. In that paper, in units with $\hbar=m=1$, $\varepsilon=\frac{2E}{k^2\lambda^2}$. It implies $E=\frac{k^{2}\lambda^{2}}{2}\varepsilon$. So, from Eq.~\eqref{eq:20}, we have $b=4\varepsilon$ or $\varepsilon_{j-1}= \frac{b_{j}}{4}$, which makes our physical energy to be $E_{j}=\frac{k^{2}\lambda^{2}}{2}\varepsilon_{j-1}$ since $j$ starts from $1$ in our case here. This conclusion is possible because, for example, when $k=1$ (which makes $q=2C$) gives Eq.~\eqref{eq:23} as $M_{rs}=4r^{2}\delta_{rs}+2C\left\{ \delta_{r,s+1} +\delta_{r,s-1}\right\}$ for $r,s,=1,2,...$. With an index change of $r=n+1$, this will reproduce $M=4T_{n,m}=4(n+1)^2\delta_{n,m}+2C\left\{ \delta_{n,m+1} +\delta_{n,m-1}\right\}$ as shown in equation $(3.12)$ in \cite{AlhaidariBahlouli2008} after the index change. The index shift is the result of the basis elements used in \cite{AlhaidariBahlouli2008} and ours defined in Eq.~\eqref{eq:21}. The above comparison is for the case where $k=1$; for other values of $k$, we will work with physical energies given in Eq.~\eqref{eq:24}. This will be the energy spectrum used as the working medium in the quantum heat machine. Table~\ref {tab:eigenvalue_confirmation} gives details of the numerical confirmation of the generalized Mathieu energy values for $k=1$ with reference to Table I in \cite{AlhaidariBahlouli2008}. 

\begin{table*}[t]
\caption{\label{tab:eigenvalue_confirmation}
Numerical comparison of the characteristic values obtained from the
generalized Mathieu matrix with the dimensionless energy eigenvalues
reported in Ref.~\cite{AlhaidariBahlouli2008}. The parameters are $k=1$, $C=5$, $q=10$, and
$N=20$, in units with $\hbar=m=L=1$. The indices satisfy $r=n+1$,
while the two eigenvalue conventions are related by
$\varepsilon_n=b_r/4$.}
\centering
\begin{tabular}{cccc}
\hline
Our index $r$
&
Ref.~\cite{AlhaidariBahlouli2008} index $n$
&
Characteristic value $b_r$
&
Dimensionless energy $\varepsilon_n=b_r/4$
\\
\hline
1  & 0  & $-2.3821588$ & $-0.5955397$ \\
2  & 1  & $17.3813808$  & $4.3453452$   \\
3  & 2  & $37.4198588$  & $9.3549647$   \\
4  & 3  & $64.8004404$  & $16.2001101$   \\
5  & 4  & $100.5067696$  & $25.1266924$   \\
6  & 5  & $144.3502080$  & $36.0875520$   \\
7  & 6  & $196.2566276$  & $49.0641569$   \\
8  & 7  & $256.1961748$  & $64.0490437$   \\
9  & 8  & $324.1548456$  & $81.0387114$   \\
10 & 9  & $400.1253380$  & $100.0313345$   \\
11 & 10 & $484.1035336$  & $121.0258834$   \\
\hline
\end{tabular}
\end{table*}

\subsection{Effects of Physical Parameters on the Energy Spectrum}

\begin{figure}
    \centering
    \includegraphics[width=\columnwidth]{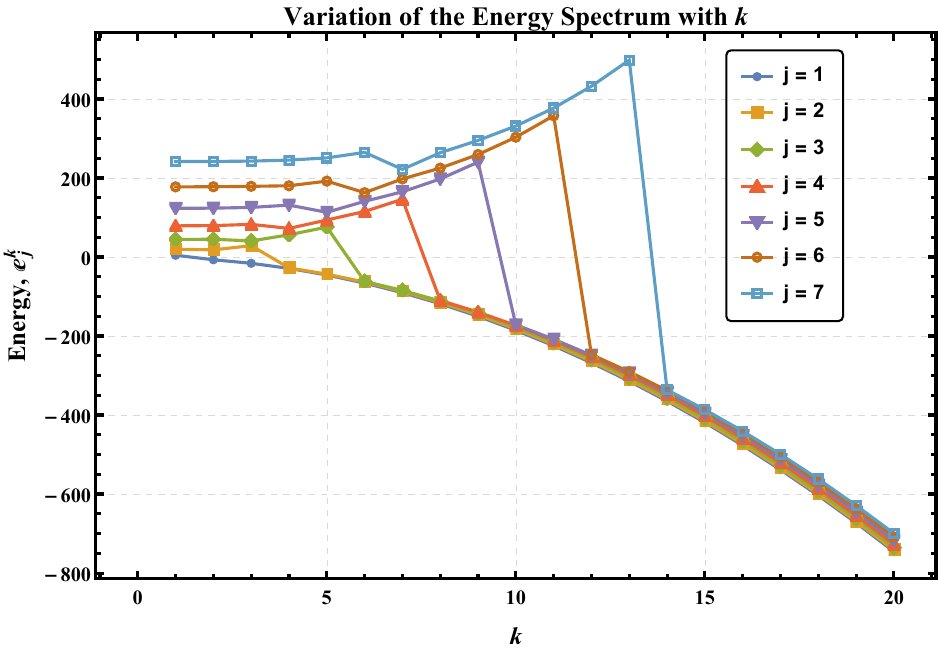}
    \caption{Variation of the first seven ordered energy levels with the structural parameter $k$, calculated using a generalized Mathieu matrix of dimension $N=80$ and $\hbar=m=L=C=1$. The spectrum displays a pronounced nonlinear dependence on $k$, with the low-lying levels decreasing at large $k$ and the higher levels joining the descending branch successively. At fixed $C$, the observed dependence combines a change in spatial frequency with the $k^2$ growth of the modulation amplitude. This behavior illustrates the strong spectral tunability introduced by the sinusoidal modulation.}
    \label{fig:Energy Spectrum vs k}
\end{figure}

\begin{figure}
    \centering
    \includegraphics[width=\columnwidth]{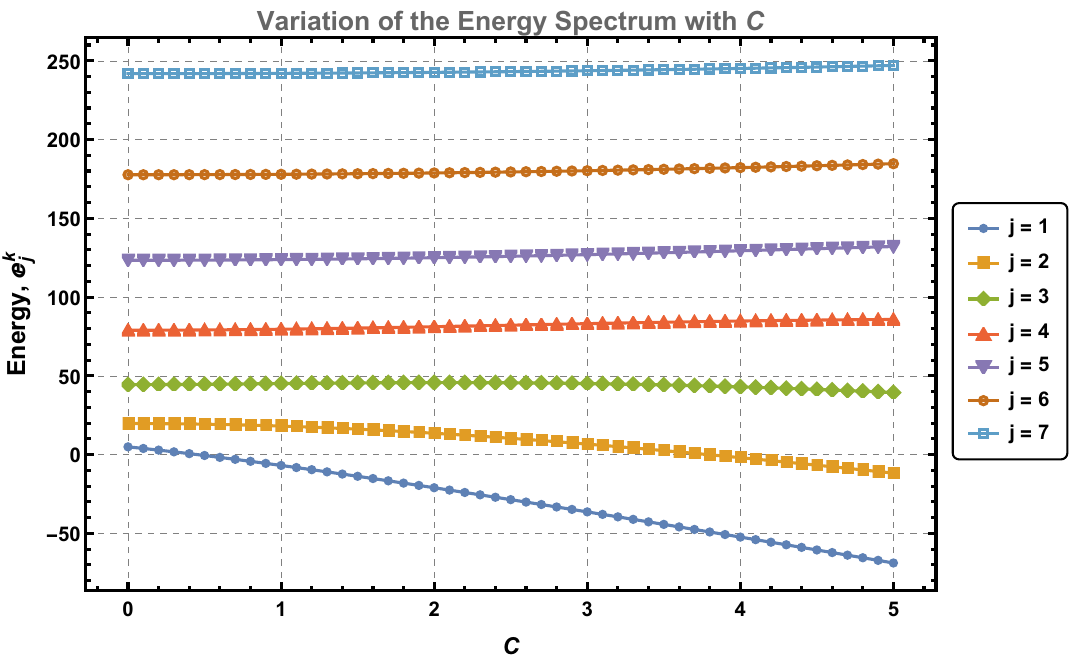}
    \caption{Variation of the first seven energy levels with the potential strength $C$ for fixed $k=2$, $\hbar=m=L=1$, and using a generalized Mathieu matrix of dimension $N=80$. The spectrum exhibits a nonlinear dependence on $C$, with different energy levels responding differently to the increasing sinusoidal modulation. This demonstrates that the potential strength provides an effective parameter for tuning the spectral properties of the working medium.}
    \label{fig:Energy Spectrum vs C}
\end{figure}

\begin{figure}
    \centering
    \includegraphics[width=\columnwidth]{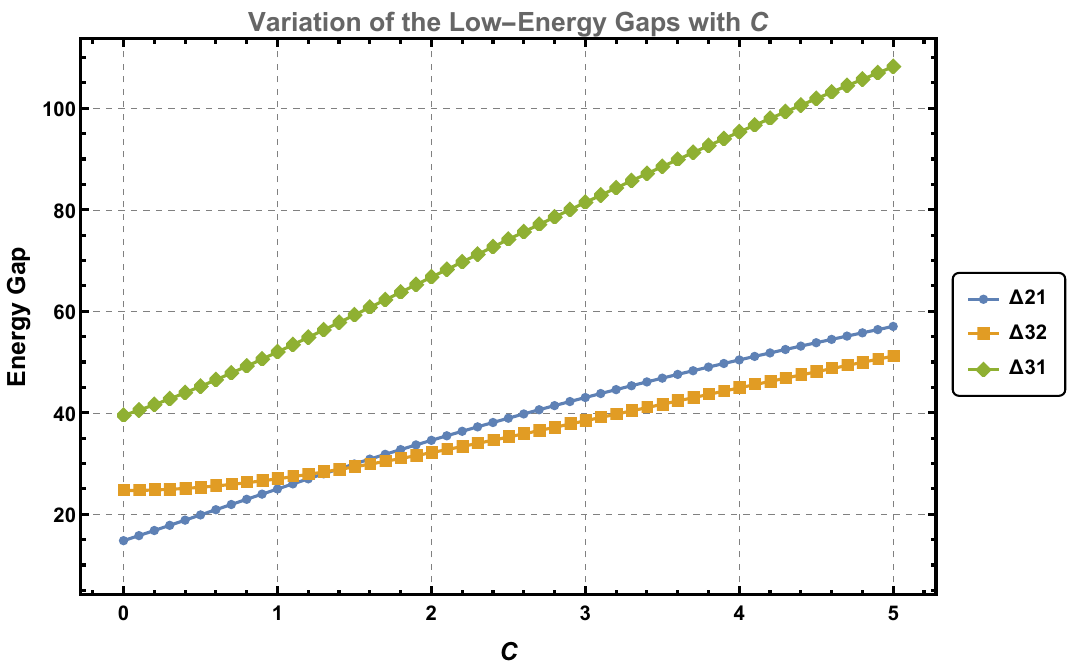}
    \caption{Variation of the low-energy gaps $\Delta_{21}=E_{2}-E_{1}$, $\Delta_{32}=E_{3}-E_{2}$, and $\Delta_{31}=E_{3}-E_{1}$ with the potential strength $C$ at $k=2$, $\hbar=m=L=1$ and using a generalized Mathieu matrix of dimension $N=80$. All gaps increase with $C$, demonstrating that the sinusoidal deformation provides direct control over the transition energies of the working medium.}
    \label{fig:Energy Gap vs C}
\end{figure}

The semi-analytical form of the energy spectrum, Eq.~\eqref{eq:24}, makes it easier to use as a working medium in a quantum heat machine. The energy spectrum depends nonlinearly on $q$ or $C$, $k$, $N$, and $L$  through the generalized Mathieu matrix eigenvalues. Fig.~\ref{fig:Energy Spectrum vs k} shows how the energy spectrum reacts strongly and nonlinearly to $k$. The low-lying levels decrease as $k$ grows, and the higher levels join this descending branch successively at larger values of $k$. This shows that $k$ is a useful parameter for adjusting the structure of the working medium. Fig.~\ref{fig:Energy Spectrum vs C} shows that the energy spectrum is nonlinearly dependent on the potential strength $C$ (has physics similar to $q$). Higher energy levels increase as $C$ increases, whereas lower levels decrease. This shows that, rather than producing a straightforward scaling of all energy levels, the sinusoidal deformation alters the spectrum nonuniformly. For quantum heat-engine applications, where energy gaps dictate the heat and work exchanged during the thermodynamic cycle, this level-structure tunability is highly appealing. As shown in Figure~\ref {fig:Energy Gap vs C}, at $k=2$, all three low-energy gaps shift positively as $C$ increases, showing that the sinusoidal deformation progressively separates the energy levels. The different growth rates of $\Delta_{21}$ and $\Delta_{32}$ confirm that the spectrum changes nonuniformly. This further shows that $C$ is a useful control parameter for tuning transitions and thermodynamic performance, while $k=2$ provides a simple representative working medium.

The boundary-reflection term of Eq.~\eqref{eq:23} has a direct spectral consequence. To first order in $C$, the level shifts are the diagonal matrix elements of the modulation in the unperturbed basis $\sqrt{2/L}\,\sin(n\lambda x)$,
\begin{align}
E_n^{(1)}&=\frac{2}{L}\,\frac{Ck^2\lambda^2}{2}\int_0^L\sin^2(n\lambda x)\cos(k\lambda x)\,dx\nonumber\\
&=\frac{Ck^2\lambda^2}{2L}\int_0^L\left[1-\cos(2n\lambda x)\right]\cos(k\lambda x)\,dx\nonumber\\
&=-\frac{Ck^2\lambda^2}{4}\,\delta_{k,2n},
\label{eq:firstorder}
\end{align}
where we have used $\int_0^L\cos(k\lambda x)\,dx=0$ and $\int_0^L\cos(2n\lambda x)\cos(k\lambda x)\,dx=(L/2)\,\delta_{k,2n}$ for positive integers $k$ and $n$. The same result follows from Eq.~\eqref{eq:23}, whose only diagonal contribution in $q$ is the boundary term $-q\,\delta_{2n,k}$; with Eq.~\eqref{eq:24} this gives $-(\hbar^2k^2\lambda^2/8m)(2mC/\hbar^2)\,\delta_{2n,k}$, in agreement with Eq.~\eqref{eq:firstorder}. At first order, therefore, a single level is displaced, and only when $k$ is even. For $k=2$ the ground level alone is lowered, so the gap $\Delta_{21}$ opens linearly in $C$, consistent with Fig.~\ref{fig:Energy Gap vs C}. For $k=4$ the first excited level alone is lowered, so $\Delta_{21}$ narrows. For odd $k$ every first-order shift vanishes, and the spectrum responds to the modulation only at order $C^2$. These selection rules anticipate the mode dependence of the thermodynamic results in Sec.~\ref{Results and Analysis}.

In summary, the parameter $q$ (or equivalently $C$) controls the strength of the sinusoidal bottom and changes the energy gaps nonlinearly, making it the most useful control parameter for a quantum heat machine. The integer $k$ changes both the number of oscillations and the coupling structure of the generalized Mathieu matrix, so it is best viewed as a parameter defining different working media. The width of the potential well, $L$, primarily sets the overall energy scale through $E\propto L^{-2}$. By contrast, $N$ is only a numerical parameter and should be chosen large enough to ensure convergence. We therefore write the spectrum as $E_{j}(k,C)$. Because $C$ is the natural continuous work parameter, whereas the integer $k$ selects the working medium, each adiabatic stroke changes only $C$ at fixed $k$, $H(k,C_1)\longrightarrow H(k,C_2)$. Therefore, as the first trial, we fix $k=2$ and vary $C_{1}\longrightarrow C_{2}$ during adiabatic strokes. In Sec.~\ref{sec:grid}, we perform a reproducible grid search over $C_1$, $C_2$, $k$, and $\sigma$ at fixed bath temperature, rather than varying $C_{2}$ alone. 
This search identifies the best sampled working-medium efficiency within its specified domain; it does not establish a global optimum.

\section{Convergence with Hilbert-space cutoff}
\label{Convergence  Test}
We test convergence with respect to the sine-basis cutoff $N$. The tests in this section cover the moderate resolutions $\sigma/L\in[0.2,3]$; the cutoffs used for each reported result are larger and are checked separately where those results are given (Secs.~\ref{Results and Analysis}--\ref{sec:finitecycles}). The position-dependent measurement kernel is first evaluated in the Dirichlet basis of Eq.~\eqref{eq:21} and then transformed to the energy basis. Using Eq.~\eqref{eq:35}, we define
\begin{equation}
  \Delta_{N}Q_{M}=|Q_{M}^{(N+2)}-Q_{M}^{(N)}|, \qquad 
  \Delta_{N}E_{j}=|E_{j}^{(N+2)}-E_{j}^{(N)}|
  \label{eq:25}
\end{equation}
to determine the cutoff $N$ required for the measurement heat $Q_M$ over the resolution interval and for the first seven energy levels, $j=1,\ldots,7$. The $Q_M$ test is performed with fixed $N_L=7$, thereby isolating the dependence on $N$; convergence in $N_L$ is tested separately below.
\begin{figure}
    \centering
    \includegraphics[width=\columnwidth]{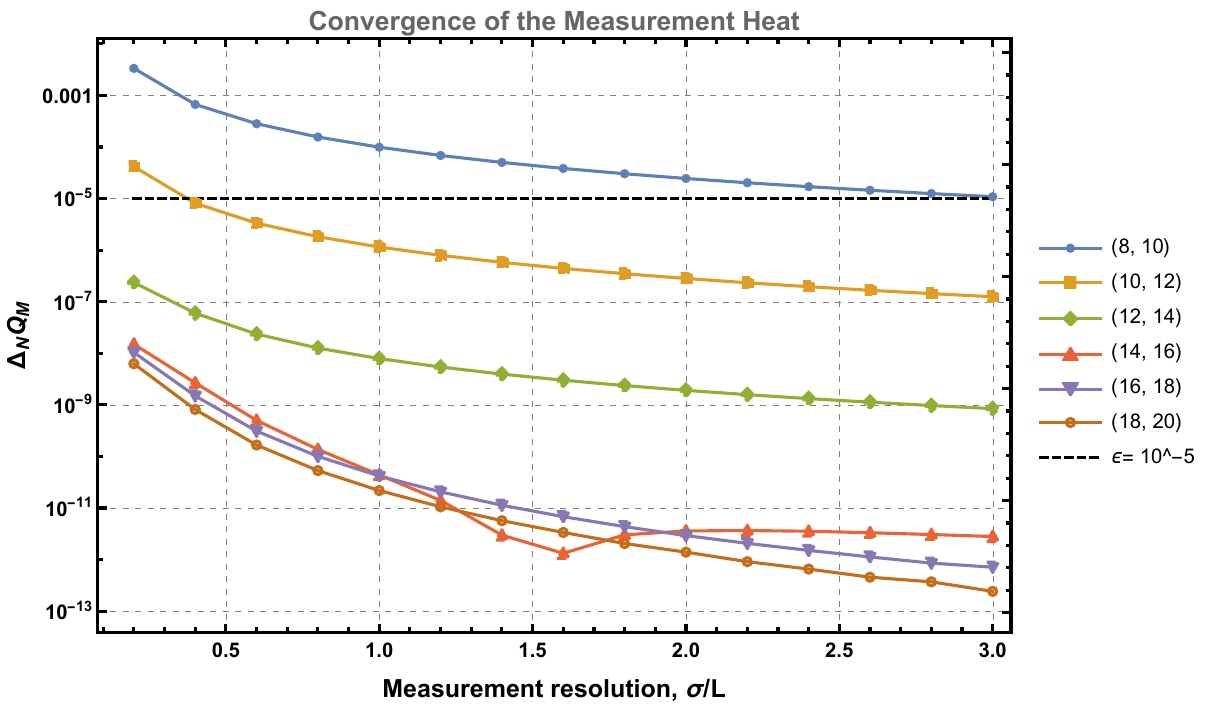}
    \caption{Convergence of the measurement-induced heat with respect to the sine-basis cutoff. Each curve shows $\Delta_NQ_M=|Q_M^{(N+2)}-Q_M^{(N)}|$ in the energy units defined by $\hbar=m=L=1$ for the indicated pair $(N,N+2)$, with $k=2$, $\beta=0.2$, $C_1=0$, $C_2=5$, and $N_L=7$. The dashed line is the adopted tolerance $\epsilon_Q=10^{-5}$. The entire interval $\sigma/L\in[0.2,3]$ first meets this tolerance for the pair $(12,14)$.}
    \label{fig:Convergence QM versus N}
\end{figure}

Figure~\ref{fig:Convergence QM versus N} shows that $\Delta_N Q_M$ decreases rapidly with $N$.
The largest difference over the plotted resolution interval falls from $3.34\times10^{-3}$ for $(8,10)$ to $4.16\times10^{-5}$ for $(10,12)$ and $2.35\times10^{-7}$ for $(12,14)$. The error is largest at small $\sigma$, where stronger measurement backaction populates higher-energy components more
efficiently. The adopted tolerance $\epsilon_Q=10^{-5}$ is first satisfied over
the entire interval $\sigma/L\in[0.2,3]$ for the pair $(12,14)$, and all larger
cutoffs remain below it. Hence $N=12$ is the smallest sufficient
sine-basis cutoff for the measurement heat, and $N=14$ provides a conservative
margin. 

\begin{figure}
    \centering
    \includegraphics[width=\columnwidth]{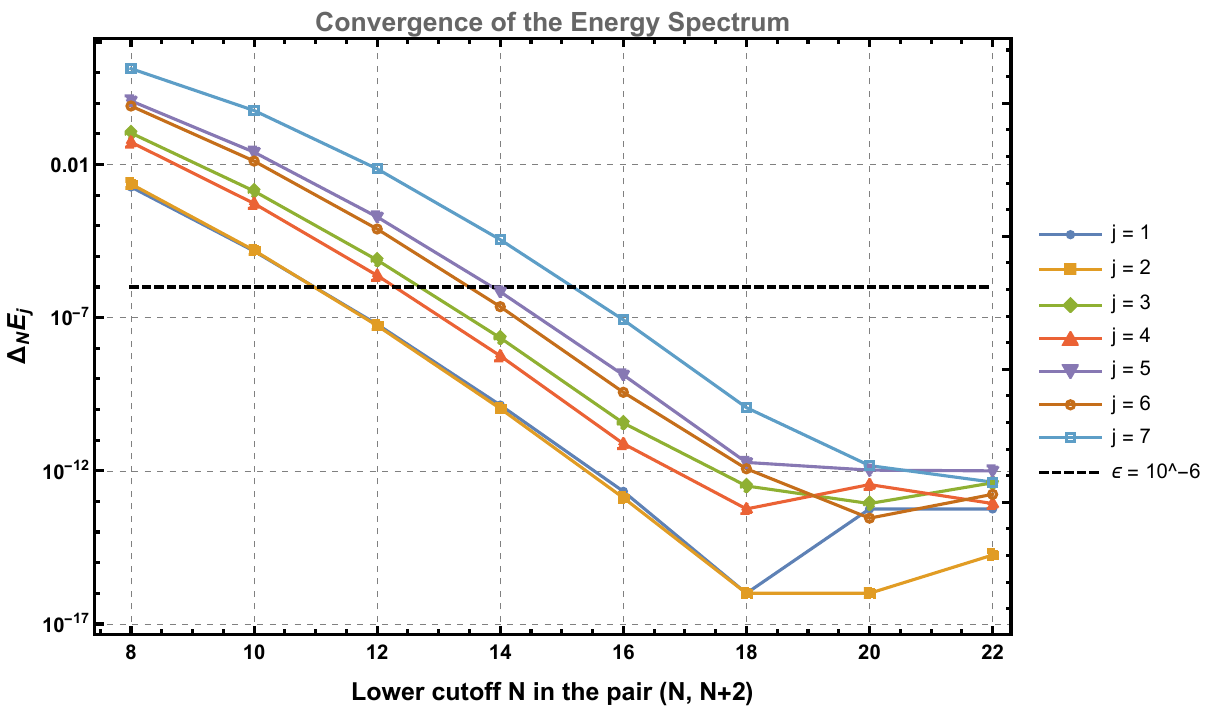}
    \caption{Convergence of the first seven ordered energy levels at $k=2$, $C_1=0$, $C_2=5$, and $\hbar=m=L=1$. The horizontal coordinate is the lower cutoff $N$ in the pair $(N,N+2)$, and the curves show $|E_j^{(N+2)}-E_j^{(N)}|$ in the corresponding energy units. The dashed line denotes $\epsilon_E=10^{-6}$. All seven levels first satisfy the tolerance for $(N,N+2)=(16,18)$.}
    \label{fig:Convergence Energy versus N}
\end{figure}

Figure~\ref{fig:Convergence Energy versus N} resolves the convergence level by level. The maximum difference among the first seven levels, $\max_{j\le7}\Delta_N E_j$, decreases
from $1.35\times10^{1}$ for $(8,10)$ to $5.79\times10^{-1}$ for $(10,12)$,
$7.21\times10^{-3}$ for $(12,14)$, and $3.52\times10^{-5}$ for $(14,16)$, all of
which exceed the adopted tolerance $\epsilon_E=10^{-6}$. It first falls below
the tolerance for $(16,18)$, where it reaches $8.49\times10^{-8}$, and it
continues to decrease to $1.15\times10^{-10}$ for $(18,20)$. Beyond this point
the differences, which are $1.48\times10^{-12}$ for $(20,22)$ and
$9.95\times10^{-13}$ for $(22,24)$, approach floating-point precision and no
longer decrease systematically. Hence $N=16$ is the smallest cutoff for which
all seven energy levels are converged, and $N=18$ provides a conservative
margin. The measurement-heat criterion is satisfied earlier, at $(12,14)$,
than the energy criterion, at $(16,18)$, so the cutoff $N=18$ can be used in the
thermodynamic calculations to satisfy both tolerances. 

\begin{table*}[t]
\caption{\label{tab:convergence}
Summary of the same Hilbert-space convergence data shown in Figs.~\ref{fig:Convergence QM versus N} and \ref{fig:Convergence Energy versus N}. The left columns give $\max_{\sigma/L\in[0.2,3]}\Delta_NQ_M$ for $\beta=0.2$, $C_1=0$, $C_2=5$, and $N_L=7$; the right columns give $\max_{j\le7}\Delta_NE_j$ at $C=5$. All differences are given in the energy units defined by $\hbar=m=L=1$; in both cases $k=2$. The adopted tolerances are $\epsilon_Q=10^{-5}$ and $\epsilon_E=10^{-6}$.}
\centering
\begin{tabular}{cc|cc}
\hline
\multicolumn{2}{c|}{\textbf{Measurement heat}} &
\multicolumn{2}{c}{\textbf{Energy spectrum}}\\
\hline
$(N,N+2)$ & $\max_{\sigma}\Delta_NQ_M$
&
$(N,N+2)$ & $\max_{j\le7}\Delta_NE_j$
\\
\hline
$(8,10)$  & $3.3407518\times10^{-3}$  & $(8,10)$  & $1.3525931\times10^{1}$  \\
$(10,12)$ & $4.1582681\times10^{-5}$  & $(10,12)$ & $5.7922040\times10^{-1}$ \\
$(12,14)$ & $2.3545785\times10^{-7}$  & $(12,14)$ & $7.2080014\times10^{-3}$ \\
$(14,16)$ & $1.4990768\times10^{-8}$  & $(14,16)$ & $3.5239980\times10^{-5}$ \\
$(16,18)$ & $1.0392085\times10^{-8}$  & $(16,18)$ & $8.4917900\times10^{-8}$ \\
$(18,20)$ & $6.2541474\times10^{-9}$  & $(18,20)$ & $1.1544898\times10^{-10}$ \\
$(20,22)$ &$ 3.8402632\times10^{-9}$                       & $(20,22)$ & $1.4779289\times10^{-12}$ \\
$(22,24)$ & $2.4064235\times10^{-9}$                       & $(22,24)$ & $9.9475983\times10^{-13}$ \\
\hline
\end{tabular}
\end{table*}
The convergence of the low-lying energy spectrum and the measurement-induced heat about the Hilbert-space cutoff is summarized in Table~\ref{tab:convergence}. It reports the same numerical data as shown in Figs.~\ref{fig:Convergence QM versus N} and \ref{fig:Convergence Energy versus N}. 
Finally,  we test the convergence of measurement heat $Q_{M}$ with the number of energy level $N_{L}$ by using $\Delta_{N_{L}}Q_{M}\left(\sigma\right)=|Q_{M}^{(N_{L}+1)}\left(\sigma\right)-Q_{M}^{(N_{L})}\left(\sigma\right)|$. This will give the appropriate thermodynamical level that can be used in subsequent calculations. Table~\ref{tab:NL_convergence} shows that measurement-induced heat converges rapidly as the number of retained energy levels $N_L$ increases. The successive difference falls below the adopted tolerance of $10^{-5}$ between $N_L=8$ and $9$ and remains below this threshold for larger truncations. The same minimum cutoff was obtained for $C_1=1$--$4$ with $C_2=5$, indicating that the convergence is robust against changes in the initial potential strength. In both Figure~\ref{fig:Convergence QM versus N} and Figure~\ref{fig:Convergence Energy versus N}, the vertical axis is presented on a logarithmic scale because the convergence differences span several orders of magnitude. This representation makes the progressive reduction of the truncation errors and their crossing of the prescribed convergence tolerances clearly visible.

\begin{table}[t]
\caption{\label{tab:NL_convergence}
Convergence of the measurement-induced heat $Q_M$ with respect to the number of retained thermodynamic energy levels $N_L$. The generalized
Mathieu matrix dimension is fixed at $N=18$, with $k=2$, $C_1=0$,
$C_2=5$, $\beta=0.2$,$\hbar=m=L=1$, and measurement resolution range $\sigma\in \left[ 0.2,3.0 \right]$. The convergence measure is
the maximum successive difference
$\max_{\sigma}\Delta_{N_L}Q_M
=\max_{\sigma}|Q_M^{(N_L+1)}-Q_M^{(N_L)}|$
over the considered measurement-resolution range. The adopted
tolerance is $\epsilon_{N_L}=10^{-5}$.}
\centering
\begin{tabular}{cccc}
\hline
$N_L$ & $N_L+1$ &
$\max_{\sigma}\Delta_{N_L}Q_M$ &
Converged \\
\hline
3  & 4  & $4.4413658\times10^{-2}$ & No  \\
4  & 5  & $8.3055275\times10^{-3}$ & No  \\
5  & 6  & $1.3286978\times10^{-3}$ & No  \\
6  & 7  & $2.0453521\times10^{-4}$ & No  \\
7  & 8  & $3.5807902\times10^{-5}$ & No  \\
8  & 9  & $7.6034758\times10^{-6}$ & Yes \\
9  & 10 & $3.9218580\times10^{-6}$ & Yes \\
10 & 11 & $2.8317622\times10^{-6}$ & Yes \\
11 & 12 & $2.1667045\times10^{-6}$ & Yes \\
\hline
\end{tabular}
\end{table}

\section{Cycle, Measurement Map, and Thermodynamic Quantities}
\label{Thermodynamic Cycles}

Following our previous work on measurement-driven quantum heat engines \cite{Osunmusanmi 2026}, we employ the same four-stroke single-bath thermodynamic cycle but replace the working medium. This construction is situated within the broader framework of quantum thermodynamic cycles \cite{Quan2007PRE,Campbell2026QST}. Unlike the $(p,q)$-deformed harmonic oscillator, the present working medium is completely characterized by the structural parameter $k$ and the potential-strength parameter $C$.

Equation~\eqref{eq:24} is the finite-basis spectrum used numerically. Its infinite-basis limit defines the exact spectrum
\begin{equation}
E_j^{(k)}(C)=\lim_{N\to\infty}E_{j,N}^{(k)}(C)
=\frac{\hbar^2k^2\lambda^2}{8m}
\mathfrak{b}_j^{(k)}\!\left(\frac{2mC}{\hbar^2}\right).
\label{eq:26}
\end{equation}
Thus Eqs.~\eqref{eq:24} and \eqref{eq:26} are not competing formulas: Eq.~\eqref{eq:24} uses the truncated eigenvalue $b_{j,N}^{(k)}(q)$, whereas Eq.~\eqref{eq:26} uses its converged infinite-matrix limit $\mathfrak{b}_j^{(k)}(q)$. Both have the same prefactor, dimensions, $ k$-dependence, and the $q=2mC/\hbar^2$ convention. At $C=0$, both reduce to the ordinary infinite-square-well spectrum $E_j=\hbar^2\pi^2j^2/(2mL^2)$ as $N\to\infty$.
The engine operates between two configurations of the working medium, $(k,C_{1})$ and $(k,C_{2})$. The baseline sweeps keep the structural parameter fixed at $k=2$ while varying $C_1\to C_2$; the grid search of Sec.~\ref{sec:grid} additionally compares the discrete media $k=1,2,3,4$ at $\beta=0.2$. Each cycle keeps $k$ fixed during both adiabatic strokes.
Consequently, the Hamiltonian changes as $H\left( k,C_{1} \right)\longrightarrow H\left( k, C_{2} \right)$ with the corresponding energy spectrum $E_{j}\left(k,C_{1} \right)\longrightarrow E_{j}\left(k, C_{2}\right)$. Initially, the system is prepared in thermal equilibrium with a single heat bath at inverse temperature $\beta=(k_BT)^{-1}$,
\begin{equation}
\rho_i
=
\sum_{n=1}^{N_{L}}
P_n^{(i)}
|n;i\rangle\langle n;i|,
\label{eq:27}
\end{equation}

where

\begin{equation}
P_n^{(i)}
=
\frac{\exp\!\left[-\beta E_n^{(i)}\right]}
{\displaystyle\sum_{n=1}^{N_{L}}
\exp\!\left[-\beta E_n^{(i)}\right]}.
\label{eq:28}
\end{equation}
where $N_{L}$ will be the number of thermodynamic levels retained, and the Mathieu generalized matrix will have a dimension $N$. For example, as established by the moderate-measurement convergence analysis of Sec.~\ref {Convergence  Test}, we have $N_{L}=12$ and $N=18$. However, the strong-measurement engine figures reported in Sec.~\ref {Results and Analysis} require the larger cutoffs $N=60$, $N_L=24$ 
to improve the approximation at $\sigma=0.05$. The accuracy of the measurement heat is assessed directly against the exact complete-space result, Eq.~\eqref{eq:36}, rather than through the first-law residual alone.
 The thermodynamic cycle consists of four quasistatic strokes: $(i)$ an adiabatic transformation $C_{1}\longrightarrow C_{2}$ during which the level populations remain unchanged while the energy spectrum changes; $(ii)$ a nonselective Gaussian measurement that injects energy into the working medium through the backaction of measurement; $(iii)$ reverse adiabatic transformation $C_2\longrightarrow C_1$; and $(iv)$ rethermalization with the initial heat bath. The work formulas assume adiabatic following of each instantaneous eigenstate as the ramp progresses. Although one-dimensional bound-state eigenvalues are nondegenerate, numerical eigenvectors should be connected between adjacent values of $C$ by maximum overlap; the minimum relevant instantaneous gap should also be monitored to justify the quasistatic idealization. The standard Gaussian-resolution position measurement is defined as
\cite{JacobsSteck2006}
\begin{equation}
M_\alpha=\frac{1}{(2\pi\sigma^2)^{1/4}}
\exp\!\left[-\frac{(\alpha-\hat{x})^2}{4\sigma^2}\right],
\qquad
\int_{-\infty}^{\infty}M_\alpha^\dagger M_\alpha\,\dd\alpha=\mathbb{I},
\label{eq:29}
\end{equation}
Here $\sigma$ has dimensions of length; numerical values quoted below are for the dimensionless ratio $\sigma/L$, with $L=1$. The nonselective map is
\begin{equation}
\mathcal{M}_\sigma(\rho)=\int_{-\infty}^{\infty}
M_\alpha\rho M_\alpha^\dagger\,d\alpha.
\label{eq:30}
\end{equation}
In the position representation,
\begin{equation}
\rho_M(x,x')=
\exp\!\left[-\frac{(x-x')^2}{8\sigma^2}\right]\rho_f(x,x').
\label{eq:31}
\end{equation}
Because $V(\hat{x})$ commutes with every $M_\alpha$, the measurement changes only the expectation of the kinetic energy. The work performed during the first adiabatic stroke is
\begin{equation}
W_I
=
\sum_{n=1}^{N_{L}}
\left(
E_{n}^{(f)}
-
E_{n}^{(i)}
\right)
P_{n}^{(i)},
\label{eq:32}
\end{equation}
where the superscripts $(i)$ and $(f)$ denote the initial and final Hamiltonians, respectively. The nonselective Gaussian measurement generates the transition matrix
\begin{equation}
T_{n,m}
=
\int_{-\infty}^{\infty}
\left|
\langle n;f|M_\alpha|m;f\rangle
\right|^2
d\alpha,
\label{eq:33}
\end{equation}
leading to the post-measurement populations
\begin{equation}
P_n^{(M)}
=
\sum_{m=1}^{N_{L}}
T_{n,m}
P_m^{(i)}.
\label{eq:34}
\end{equation}
In the complete Hilbert space, $T$ is column stochastic. After truncation at $N_L$, $\sum_{n\leq N_L}T_{nm}<1$ whenever the measurement transfers probability to omitted levels. We therefore further monitor both the missing probability and the first-law residual as cutoff diagnostics. Renormalizing the truncated columns would define a different, projected measurement channel, and is not done here.
The corresponding measurement-induced heat is
\begin{equation}
Q_M
=
\sum_{n,m=1}^{N_{L}}
\left(
E_{n}^{(f)}
-
E_{m}^{(f)}
\right)
T_{n,m}
P_{m}^{(i)}.
\label{eq:35}
\end{equation}
Alternatively, direct differentiation of Eq.~\eqref{eq:31} gives the exact complete-space result
\begin{equation}
Q_M=\Tr\!\left[H_f\mathcal{M}_\sigma(\rho_f)\right]
-\Tr(H_f\rho_f)
=\frac{\hbar^2}{8m\sigma^2}.
\label{eq:36}
\end{equation}
Here, $Q_M$ is independent of $C_2$, $k$, temperature $\beta$, and the premeasurement state $\rho_{i}$.  
This established identity is Eq.~(21) of Ref.~\cite{Yi2017PRE}. Appendix~\ref{app:exactQM} rederives it for the present boundary conditions and uses it as an independent numerical benchmark.
 A numerical verification similar to Table~\ref{tab:NL_convergence} was obtained to test for the convergence of the thermodynamical levels $N_{L}$ by using $\delta_{N_L}Q_M\equiv\max_{\sigma}|Q_M^{(N_L)}-\hbar^2/(8m\sigma^2)|$. 
Table~\ref{tab:QM_exact_convergence} provides an independent convergence check by comparing the truncated measurement-induced heat with the exact complete-space Gaussian result. The deviation decreases steadily with increasing $N_L$ and first falls below the adopted tolerance of $10^{-5}$ at $N_L=12$. Since $N_L=12$ also lies within the converged region obtained from the successive-level test in Table~\ref{tab:NL_convergence}, this further confirms that $N_L=12$ can be used for subsequent thermodynamic calculations. We nevertheless use Eq.~\eqref{eq:35} in numerical computations because it directly contains the energy spectrum. This comparison, moreover, is carried out over the stated interval $\sigma\in[0.2,3.0]$ and justifies $N_L=12$ only over that interval. The strong-measurement sweep at $\sigma=0.05$ reported below is assessed separately, through the relative criterion introduced at the start of Sec.~\ref{Results and Analysis}.

\begin{table}[t]
\caption{\label{tab:QM_exact_convergence}
Convergence of the truncated measurement-induced heat
$Q_M^{(N_L)}$ toward the exact complete-space Gaussian
measurement result,
$Q_M^{\rm exact}=\hbar^2/(8m\sigma^2)$.
The generalized Mathieu matrix dimension is fixed at $N=18$,
with $k=2$, $C_1=0$, $C_2=5$, $\beta=0.2$, $\hbar=m=L=1$, and measurement resolution range $\sigma\in \left[ 0.2,3.0 \right]$. The reported quantity is
$\max_{\sigma}|Q_M^{(N_L)}-Q_M^{\rm exact}|$ with adopted tolerance is $\epsilon_Q=10^{-5}$.}

\centering
\begin{tabular}{ccc}
\hline
$N_L$ &
$\max_{\sigma}|Q_M^{(N_L)}-Q_M^{\rm exact}|$ &
Converged \\
\hline
3  & $5.4312928\times10^{-2}$ & No  \\
4  & $9.8992693\times10^{-3}$ & No  \\
5  & $1.5937419\times10^{-3}$ & No  \\
6  & $2.6504407\times10^{-4}$ & No  \\
7  & $6.0508859\times10^{-5}$ & No  \\
8  & $2.4700957\times10^{-5}$ & No  \\
9  & $1.7097481\times10^{-5}$ & No  \\
10 & $1.3175623\times10^{-5}$ & No  \\
11 & $1.0343861\times10^{-5}$ & No  \\
12 & $8.1771567\times10^{-6}$ & Yes \\
13 & $6.6033786\times10^{-6}$ & Yes \\
14 & $5.3752910\times10^{-6}$ & Yes \\
15 & $4.4554983\times10^{-6}$ & Yes \\
\hline
\end{tabular}
\end{table}

The work associated with the reverse adiabatic stroke is
\begin{equation}
W_{II}
=
\sum_{n=1}^{N_{L}}
\left(
E_{n}^{(i)}
-
E_{n}^{(f)}
\right)
P_{n}^{(M)},
\label{eq:37}
\end{equation}
while the heat exchanged with the thermal reservoir is
\begin{equation}
Q_T
=
\sum_{n=1}^{N_{L}}
E_{n}^{(i)}
\left(
P_{n}^{(i)}
-
P_{n}^{(M)}
\right).
\label{eq:38}
\end{equation}
The first law of thermodynamics over one complete cycle is
\begin{equation}
W_I+Q_M+W_{II}+Q_T=0,
\label{eq:39}
\end{equation}
with the net cycle work
\begin{equation}
W_{\rm cyc}
=
W_I+W_{II},
\label{eq:40}
\end{equation}
Combining Eqs.~\eqref{eq:32} and \eqref{eq:37} gives the level-resolved decomposition
\begin{equation}
W_{\rm cyc}=\sum_{n=1}^{N_L}
\underbrace{\left(E_n^{(f)}-E_n^{(i)}\right)
\left(P_n^{(i)}-P_n^{(M)}\right)}_{w_n}.
\label{eq:levelwork}
\end{equation}
Equation~\eqref{eq:levelwork} exposes the physical mechanism: work is obtained only when the measurement-induced population redistribution is correlated with the nonuniform level shifts generated by changing $C$. A uniform additive energy shift would give zero cycle work, and a purely multiplicative rescaling provides a useful benchmark against which the sinusoidal deformation should be compared. The reduced working-medium efficiency is given as 
\begin{equation}
\eta_{wm}
=
-\frac{W_{\rm cyc}}{Q_M},
\qquad
Q_M>0,\;
W_{\rm cyc}<0.
\label{eq:41}
\end{equation}
Throughout this work, the physically admissible engine regime is
identified by
\begin{equation}
Q_M>0,\qquad
W_{\rm cyc}<0,\qquad
Q_T<0,\qquad
0<\eta_{wm}<1.
\label{eq:42}
\end{equation}

Since $Q_M$ reflects the energy provided to the working medium by the nonselective measurement and excludes the energetic cost of operating and resetting a physical measurement device, it is crucial to note that Eq.~\eqref{eq:41} defines a reduced working-medium efficiency. For an explicit von Neumann pointer realization of the Gaussian measurement with a perfect cyclic apparatus \cite{Elouard2017PRL,Seah2020PRL}, the total energetic cost of one measurement is at least $Q_M+k_{B}T_{A}\Delta S_{A}$, where $T_A$ is the apparatus-reservoir temperature and $\Delta S_A$ is the entropy generated in the measurement apparatus. The corresponding device-level efficiency is therefore bounded by 
\begin{equation}
    \eta_{\rm dev}\leq{}\frac{\eta_{\rm wm}}
{1+k_BT_A\Delta S_A/Q_M}
\leq
\eta_{\rm wm}.
\label{eq:43}
\end{equation}
The practical device efficiency would be further diminished by additional expenses related to reading, finite-time control, and detector reset. We limit our numerical analysis to the reduced working-medium efficiency $\eta_{\rm wm}$ of Eq.~\eqref{eq:41} since the current work concentrates on the spectrum features of the sinusoidal working medium and their impact on the thermodynamic cycle.

\subsection{Performance bound and rescaled-well benchmark}
The first law, Eq.~\eqref{eq:39}, gives $-W_{\rm cyc}=Q_M+Q_T$. In the engine regime $Q_M>0$, $W_{\rm cyc}<0$, and $Q_T<0$, and therefore
\begin{equation}
0<{}\eta_{\rm wm}=1+\frac{Q_T}{Q_M}{}<1.
\label{eq:efficiency_bound}
\end{equation}

This model-independent consistency bound follows from the stated engine conditions. Approaching unity requires $Q_T/Q_M\to0^-$; this condition alone does not establish thermodynamic reversibility, which requires a separate entropy-production analysis.
 Apparatus entropy production makes the device-level inequality in Eq.~\eqref{eq:43} strictly tighter in any irreversible realization.

As a formal spectral reference, consider $H_f=aH_i$ with $a>1$ and unchanged eigenfunctions. At fixed domain this also rescales the kinetic coefficient and would require effective-mass control or a Hamiltonian emulator. It is not the same physical operation as changing only the local modulation amplitude, nor as moving hard walls.
 Because the final Hamiltonian is $H_f=aH_i$, the Gaussian measurement injects $Q_M^{(a)}=a\hbar^2/(8m\sigma^2)$. Equations~\eqref{eq:32} and \eqref{eq:37} then imply
\begin{equation}
W_{\rm cyc}^{(a)}=-\frac{a-1}{a}Q_M^{(a)},\qquad
\eta_{\rm wm}^{(a)}=1-\frac{1}{a}.
\label{eq:scaled_bound}
\end{equation}
Thus, a spectral deformation does not possess a universal advantage over rescaling: an unconstrained rescaling approaches the bound in Eq.~\eqref{eq:efficiency_bound} as $a\to\infty$. A meaningful advantage must instead be quoted in terms of a matched control range, energy scale, or experimental resource. 
The difference $\Delta\eta=\eta_{\rm wm}-\eta_{\rm wm}^{(a)}$ is therefore a formal comparison until a common implementation resource is specified. The physically matched test below instead compares local-potential controls at fixed mass and domain.

\subsection{Pairwise gap criterion for work conversion}
\label{sec:paircriterion}
For the quasistatic cycle, label the ordered, adiabatically connected levels by $n$. The initial Gibbs probabilities obey $p_m\geq p_n$ for $m<n$. Hermiticity of the Gaussian Kraus operators gives $T_{nm}=T_{mn}$. In complete space define, for $n>m$,
\begin{equation}
J_{nm}=T_{nm}(p_m-p_n)\geq0,\quad
g_{nm}^{i,f}=E_n^{i,f}-E_m^{i,f}>0.
\end{equation}
Pairing the terms with exchanged indices gives
\begin{equation}
\begin{aligned}
Q_M&=\sum_{n>m}J_{nm}\,g_{nm}^f,\\
W_{\rm out}&=-W_{\rm cyc}=\sum_{n>m}J_{nm}\left(g_{nm}^f-g_{nm}^i\right).
\end{aligned}
\end{equation}
For $Q_M>0$, introduce $\omega_{nm}=J_{nm}g_{nm}^f/Q_M$, so $\omega_{nm}\geq0$ and $\sum\omega_{nm}=1$. Then
\begin{equation}
\eta_{\rm wm}=1-\sum_{n>m}\omega_{nm}\frac{g_{nm}^i}{g_{nm}^f}.
\label{eq:paircriterion}
\end{equation}
This is a rearrangement of the established cycle formulas~\cite{Yi2017PRE,Ding2018PRE}, not a new measurement-engine principle. Its practical role is to identify the contributing transitions. Work extraction occurs if and only if the weighted gap ratio is below one. Relative to a specified uniform spectral reference $a>1$,
\begin{equation}
\eta_{\rm wm}>1-a^{-1}
\quad\Longleftrightarrow\quad
\sum_{n>m}\omega_{nm}\frac{g_{nm}^i}{g_{nm}^f}<a^{-1}.
\label{eq:advantagecriterion}
\end{equation}
In particular, $g_{nm}^f>a g_{nm}^i$ for every transition with nonzero weight is sufficient; exceeding the reference on one weakly weighted transition is not. For two different deformed media, the analogous comparison uses each medium's own weights: retaining one common transition matrix would generally be incorrect. This criterion applies to diagonal adiabatic input populations and complete-space symmetric measurement transitions. Finite-time coherences require the density-operator treatment below. Projected transition matrices can violate the normalization needed for Eq.~\eqref{eq:paircriterion}; leakage must be quantified rather than normalized away.

\section{Results}
\label{Results and Analysis}

Throughout this section, the inverse temperature of the bath is fixed at $\beta=0.2$ in units $\hbar=m=L=1$. Before presenting the thermodynamic results, we briefly comment on the
choice of the measurement resolution and the thermodynamic level
truncation used below. The convergence analysis of Section~\ref{Convergence  Test} established $N=18$ as a stable generalized Mathieu matrix cutoff and $N_L=12$ as an appropriate thermodynamic truncation over the moderate-measurement range considered there. In the following, we additionally consider the
strong-measurement regime $\sigma=0.05$ in order to obtain an appreciable
measurement-induced energy input and to explore its effect on the
thermodynamic performance of the working medium. The stronger measurement naturally leads to slower absolute convergence. For the strong-measurement regime, we quantify convergence using the relative successive difference.

\begin{equation}
\epsilon_{\rm rel}^{(N_L)}
=
\frac{
\left|Q_M^{(N_L+1)}-Q_M^{(N_L)}\right|
}{
\left|Q_M^{(N_L+1)}\right|
}.
\label{Eq:44}
\end{equation}
for the relative stability of $Q_M$ at
$\sigma=0.05$. Although the stringent absolute tolerance of $10^{-5}$
is approached more slowly, the successive truncation differences
decrease systematically with increasing $N_L$. For example, the change
from $N_L=12$ to $13$ is approximately $3.2\times10^{-2}$ compared
with $Q_M\simeq50$, corresponding to a relative variation of only
about $6\times10^{-4}$. The difference continues to decrease to
approximately $1.2\times10^{-4}$ between $N_L=17$ and $18$.
This monotonic reduction, together with the close agreement with the
exact measurement heat and the small first-law residual, supports the
numerical stability of the finite-level approximation in the
strong-measurement regime. In addition, the exact result for $Q_M$ provides an independent benchmark for assessing the residual truncation error.
The moderate-resolution cutoffs are not sufficient at $\sigma=0.05$: the smaller calculation exhibits detectable probability leakage and a non-negligible first-law residual. We therefore repeated the strong-measurement sweep with $N=60$ and $N_L=24$. For $C_1=3$ and $C_2\in[0,6]$, the resulting measurement heat lies in $Q_M\in[49.996,\,50.000]$, within a relative deviation of $8\times10^{-5}$ of the exact value $\hbar^2/(8m\sigma^2)=50$, and the maximum absolute first-law residual over this sweep is approximately $4.3\times10^{-6}$. Because $Q_M$ is larger by more than an order of magnitude than in the moderate-resolution regime of Sec.~\ref{Convergence  Test}, we assess convergence at $\sigma=0.05$ through the relative criterion of Eq.~\eqref{Eq:44} rather than the absolute tolerance $10^{-5}$ adopted there. The $\sigma=0.05$ sweep illustrates the dependence of the cycle on $C_2$ in the strong-measurement regime; the optimization and mode comparisons of Secs.~\ref{sec:grid}--\ref{sec:finitecycles} are carried out at moderate resolution, where the absolute tolerance is also met.

\begin{figure}
    \centering
    \includegraphics[width=\columnwidth]{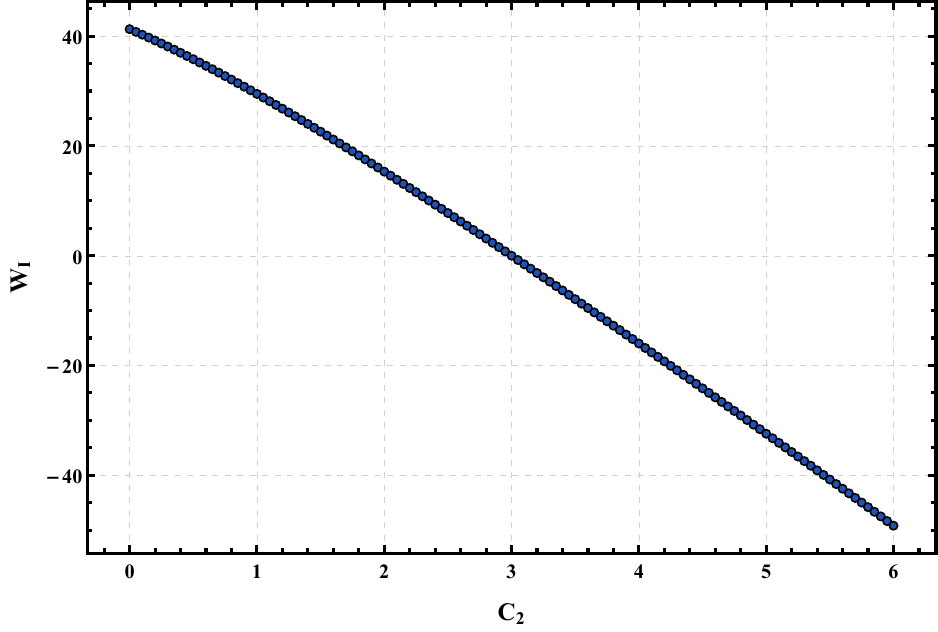}
    \caption{First adiabatic work $W_{I}$ as a function of the final potential strength $C_{2}$, for $C_{1}=3$, $k=2$, $N=60$, $\hbar=m=L=1$, $\beta =0.2$, and $N_{L}=24$. The work vanishes at $C_{2}=C_{1}$, is positive for $C_{2}<C_{1}$, and becomes negative for $C_{2}>C_{1}$. This behavior reflects the thermally weighted change in the energy spectrum during the quasistatic adiabatic stroke.}
    \label{fig:WI versus C2}
\end{figure}

Figure~\ref{fig:WI versus C2} displays the first adiabatic work $W_{I}$ that decreases continuously with $C_{2}$ and changes sign at $C_{2}=C_{1}$. For $C_{2}<C_{1}$, energy must be supplied to the working medium, while for $C_{2}>C_{1}$, the system releases work during the stroke. This shows that the change in the amplitude of the sinusoidal potential determines the direction and magnitude of the adiabatic work.

\begin{figure}
    \centering
    \includegraphics[width=\columnwidth]{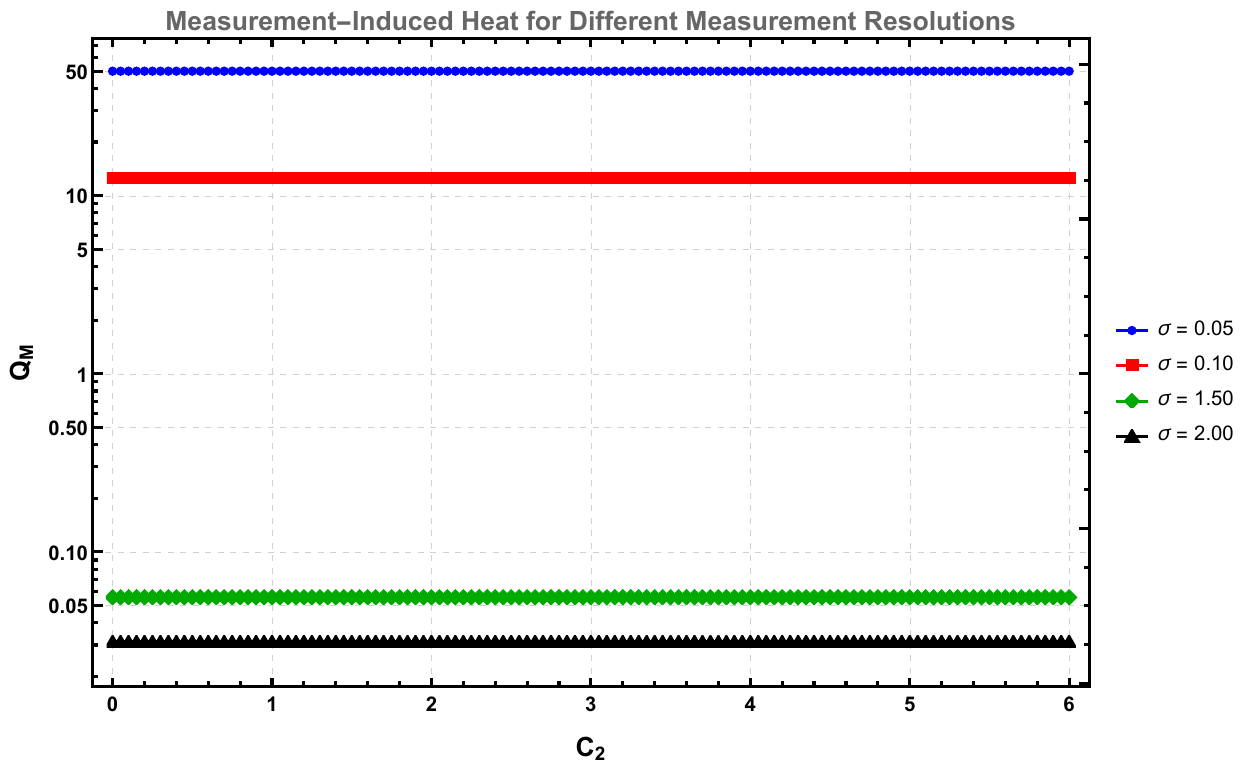}
\caption{Measurement-induced heat $Q_M$ as a function of the final potential
strength $C_2$ for several Gaussian measurement resolutions
$\sigma=0.05$, $0.10$, $1.50$, and $2.00$, with
$C_1=3$, $k=2$, $N=60$, $N_L=24$, $\beta=0.2$, and
$\hbar=m=L=1$ using Eq.~\eqref{eq:35}. A logarithmic vertical scale is used to display all
measurement strengths clearly. For each fixed $\sigma$, $Q_M$ is
approximately independent of $C_2$, while its magnitude follows the
strong inverse dependence on $\sigma$. In particular,
$\sigma=0.05$ gives $Q_M\simeq 50$, consistent with the exact
complete-space result $Q_M=\hbar^2/(8m\sigma^2)$.}
\label{fig:QM versus C2}
\end{figure}

\begin{figure}
    \centering    \includegraphics[width=\columnwidth]{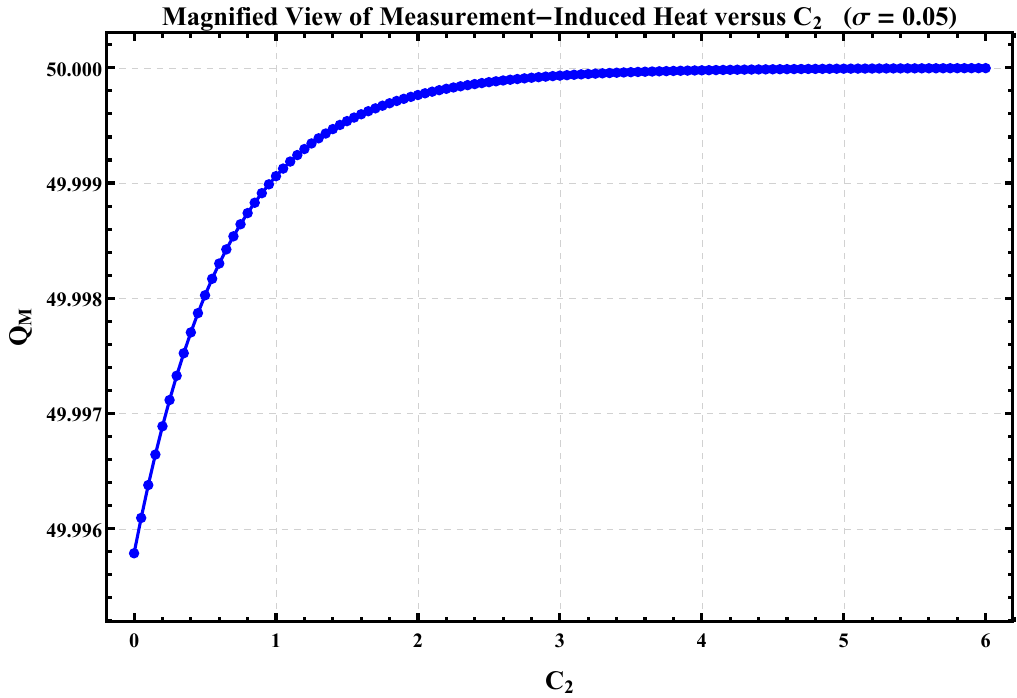}
    \caption{Magnified linear-scale view of the measurement-induced heat $Q_M$ as a function of the final potential strength $C_2$ for the strongest measurement resolution $\sigma=0.05$. The parameters are
$C_1=3$, $k=2$, $N=60$, $N_L=24$, $\beta=0.2$, and $\hbar=m=L=1$. The measurement-induced heat remains extremely close to $Q_M=50$ throughout the considered range of $C_2$, confirming the near independence of $Q_M$ from the final potential strength observed
in Figure~\ref{fig:QM versus C2} and its consistency with the complete-space result
$Q_M=\hbar^2/(8m\sigma^2)=50$.}
    \label{fig:QM versus C2 - 8a}
\end{figure}

Figure~\ref{fig:QM versus C2} illustrates the dependence of the measurement-induced heat
on the Gaussian measurement resolution. For each fixed value of
$\sigma$, $Q_M$ is essentially independent of the final potential
strength $C_2$, while its magnitude increases strongly as the
measurement becomes sharper. In particular, for $\sigma=0.05$,
the measurement heat approaches $Q_M\simeq 50$, in agreement with
the exact complete-space result
$Q_M=\hbar^2/(8m\sigma^2)$. The logarithmic representation also
makes clear the inverse-square dependence of the injected energy
on the measurement resolution. The choice $\sigma=0.05$ is motivated by the need to operate in a
strong-measurement regime where the measurement backaction provides a
substantial energetic input to the working medium. From the exact
relation $Q_M=\frac{\hbar^2}{8m\sigma^2}$, the injected energy increases rapidly as the measurement resolution
decreases. For example, in the units $\hbar=m=1$, $\sigma=0.05$
gives $Q_M=50$, whereas $\sigma=0.2$ gives only $Q_M=3.125$.
Thus, the smaller value of $\sigma$ provides a significantly stronger
measurement-induced energy resource, making the resulting work
extraction and efficiency more clearly resolved in the thermodynamic
cycle. To further examine the apparent $C_{2}$-independence of the strongest-measurement regime, Figure~\ref{fig:QM versus C2 - 8a}  provides a magnified linear-scale view of the measurement-induced heat for $\sigma=0.05$. While the \(\sigma=0.05\) curve in Figure~\ref{fig:QM versus C2} appears essentially constant on the logarithmic scale, the enlarged representation reveals only a minute variation of $Q_{M}$ around the exact complete-space value $Q_{M}=50$. This confirms that the residual dependence on $C_{2}$ is numerically negligible over the range of parameters considered.

\begin{figure}
    \centering
    \includegraphics[width=\columnwidth]{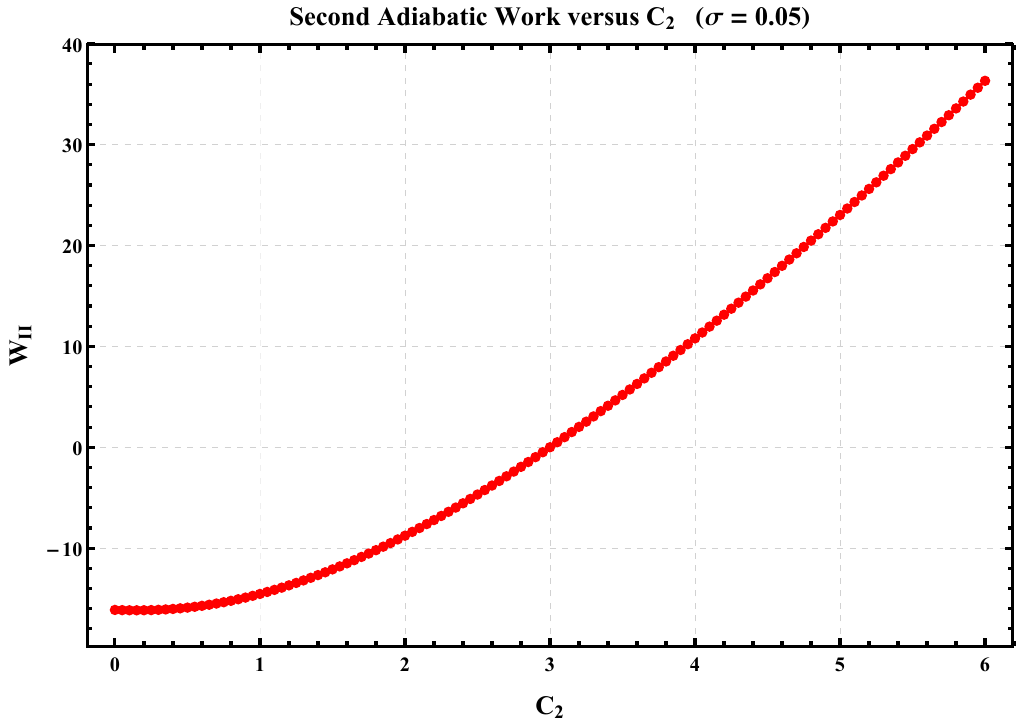}
    \caption{Second adiabatic work $W_{II}$ as a function of the final potential strength $C_{2}$ for $C_{1}=3$, $k=2$, $N=60$, $\hbar=m=L=1$, $\beta =0.2$, $N_{L}=24$, and measurement resolution $\sigma =0.05$. The work increases nonlinearly with $C_{2}$ and vanishes at $C_{2}=C_{1}$, as required when the initial and final Hamiltonians coincide. The sign change across $C_{2}=3$ reflects the reversal of the spectral change during the second adiabatic stroke.}
    \label{fig:WII versus C2}
\end{figure}

Also, figure~\ref{fig:WII versus C2} shows how the second adiabatic work $W_{II}$ increases nonlinearly with $C_{2}$ and changes sign at $C_{2}=C_{1}=3$. For $C_{2} < C_{1}$, $W_{II}<0$, while for $C_{2}>C_{1}$, $W_{II}>0$. The zero crossing provides an important consistency check, since no work is associated with the reverse adiabatic stroke when the initial and final Hamiltonians are identical. Unlike $W_{I}$, however, the magnitude of $W_{II}$ also reflects the measurement-modified populations $P_{n}^{(M)}$.

\begin{figure}
    \centering
    \includegraphics[width=\columnwidth]{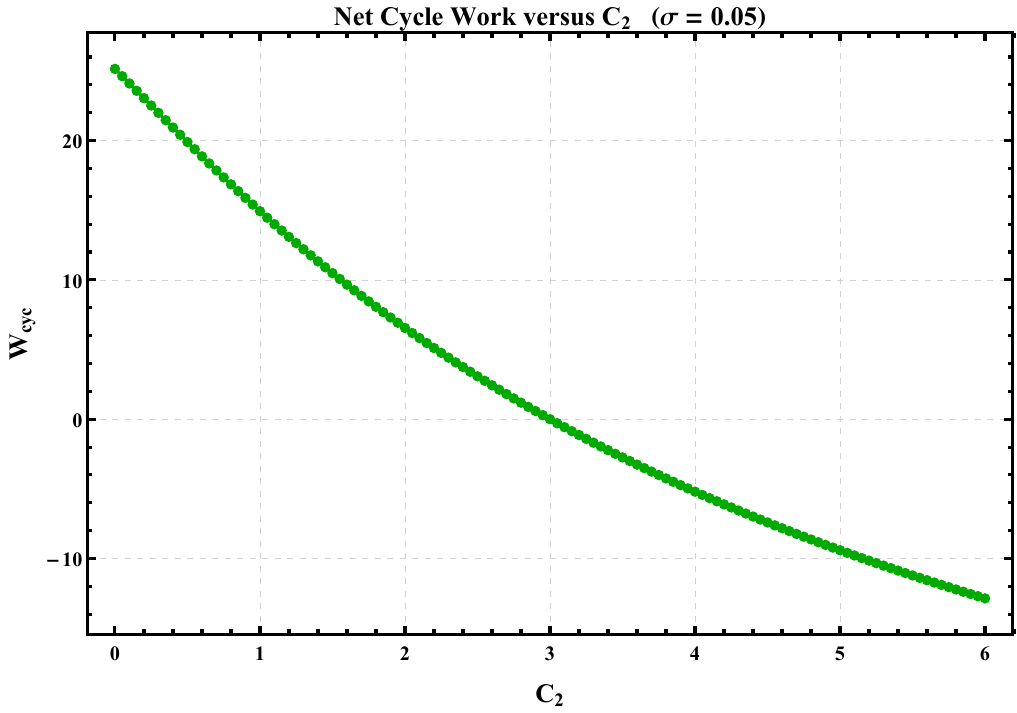}
    \caption{Net cycle work $W_{\rm cyc}=W_{I}+W_{II}$ as a function of the final potential strength $C_{2}$ for $C_{1}=3$, $k=2$, $N=60$, $\hbar=m=L=1$, $\beta =0.2$, $N_{L}=24$, and measurement resolution $\sigma =0.05$. The net work decreases with increasing $C_{2}$ and changes sign near $C_{2}=C_{1}$. The region $C_{2}>C_{1}$, where $W_{\rm cyc}<0$, corresponds to net work extraction under the adopted sign convention.}
    \label{fig:Wcyc versus C2}
\end{figure}

As shown in figure~\ref{fig:Wcyc versus C2}, as $C_2$ increases, the net cycle work steadily falls and changes sign at roughly $C_2=C_1=3$. $W_{\rm cyc}>0$ indicates net work given to the working medium for $C_2<C_1$, while $W_{\rm cyc}<0$ indicates net work extraction from the cycle for $C_2>C_1$. The magnitude of the extracted work increases with $C_2$, indicating that the sinusoidal potential strength provides direct control over the working medium's work production.

\begin{figure}
    \centering
    \includegraphics[width=\columnwidth]{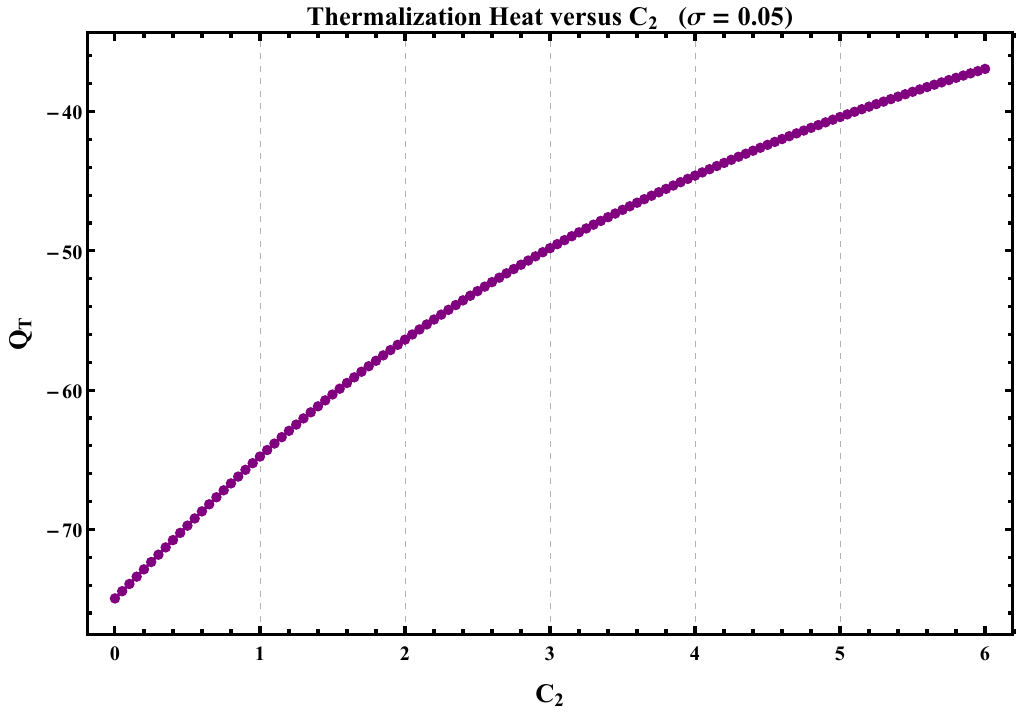}
    \caption{Thermalization heat $Q_T$ as a function of the final potential strength $C_2$ for $C_1=3$, $k=2$, $N=60$, $N_L=24$, $\beta=0.2$, and $\sigma=0.05$. The thermalization heat remains negative throughout the considered range, indicating that the working medium releases heat to the thermal reservoir during the
final stroke. Together with $Q_M>0$ and $W_{\rm cyc}<0$, the results identify $C_2>C_1$ as the work-producing regime of the measurement-driven quantum engine.}
\label{fig:QT versus C2}
\end{figure}

The working medium releases heat to the thermal reservoir during the last stroke, as evidenced by the thermalization heat remaining negative throughout the examined range of $C_2$, as shown in figure~\ref{fig:QT versus C2}. The threshold for work-extraction is identified at $C_2=C_1=3$ by the change of sign of $W_{\rm cyc}$ in conjunction with $Q_M>0$. The net cycle work disappears at $C_2=C_1$, but the requirements $Q_M>0$, $W_{\rm cyc}<0$, and $Q_T<0$ are simultaneously met for $C_2>C_1$. For the parameters considered, the measurement-driven quantum engine's work-producing regime is defined as $C_2>C_1$.

\begin{figure}
    \centering
 \includegraphics[width=\columnwidth]{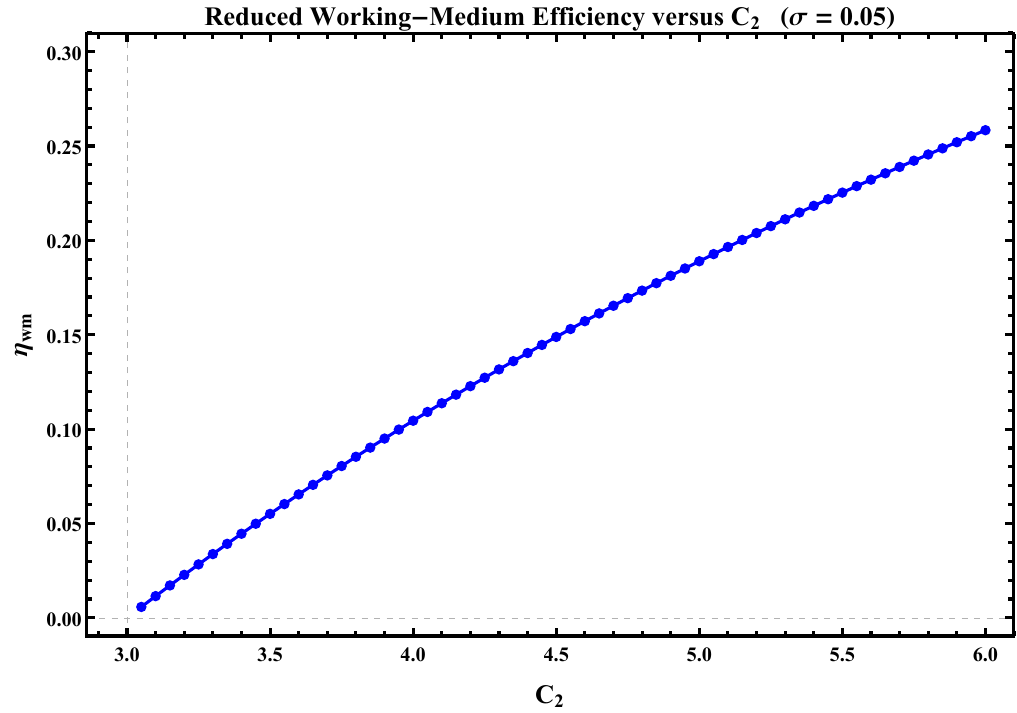}
    \caption{Reduced working-medium efficiency $\eta_{\rm wm}=-W_{\rm cyc}/Q_M$ as a function of $C_2$ for $C_1=3$, $k=2$, $\beta=0.2$, and $\sigma/L=0.05$. Computed with the converged truncation $N=60$, $N_L=24$ (maximum first-law residual $4.3\times10^{-6}$ over this sweep); $\eta_{\rm wm}$ reaches approximately $0.2572$ over the displayed range and excludes measurement-apparatus costs.}
\label{fig:eta_nm versus C2}
\end{figure}

Figure~\ref{fig:eta_nm versus C2} shows that a greater shift in the sinusoidal potential strength improves the fraction of measurement-supplied energy transformed into extracted work, as seen by the reduced working-medium efficiency increasing steadily for $C_2>C_1$. The efficiency stays within the physically permissible range $0<\eta_{\rm wm}<1$ throughout the work-producing regime and achieves a maximum value of $\eta_{\rm wm}^{\rm max}\simeq 0.2572$ over the range of $C_2$ taken into consideration. This indicates that the measurement-driven quantum engine's thermodynamic performance can be effectively tuned using the potential strength $C$.

Furthermore, Table~\ref{tab:baseline_ISW} shows that the undeformed configuration
$C_1=0$ already supports work extraction for $C_2>0$, with
$Q_M>0$, $W_{\rm cyc}<0$, and $Q_T<0$. The magnitude of the extracted
work and the reduced working-medium efficiency increase with $C_2$,
while $Q_M$ remains close to the exact strong-measurement value
$Q_M^{\rm exact}=50$. This provides a useful reference for assessing
the additional thermodynamic effect of operating between two already
modulated configurations with $C_1>0$.

\begin{table*}[t]
\caption{\label{tab:baseline_ISW}
Baseline thermodynamic performance for an initially undeformed
infinite square well, $C_1=0$, followed by a modulation to $C_2$.
The calculations use $k=2$, generalized Mathieu matrix cutoff
$N=60$, thermodynamic-level cutoff $N_L=24$, inverse temperature
$\beta=0.2$, measurement resolution $\sigma=0.05$, and
$\hbar=m=L=1$. The columns show the first adiabatic work $W_I$,
measurement-induced heat $Q_M$, second adiabatic work $W_{II}$,
net cycle work $W_{\rm cyc}=W_I+W_{II}$, thermalization heat $Q_T$,
and reduced working-medium efficiency
$\eta_{\rm wm}=-W_{\rm cyc}/Q_M$.}
\centering
\begin{tabular}{ccccccc}
\hline
$C_2$ &
$W_I$ &
$Q_M$ &
$W_{II}$ &
$W_{\rm cyc}$ &
$Q_T$ &
$\eta_{\rm wm}$ \\
\hline
1 & $-11.292158$ & $49.998697$ & $5.219359$  & $-6.072799$  & $-43.925897$ & $0.121459$ \\
2 & $-24.970590$ & $49.999598$ & $13.476149$ & $-11.494441$ & $-38.505157$ & $0.229891$ \\
3 & $-39.871548$ & $49.999861$ & $23.842336$ & $-16.029212$ & $-33.970649$ & $0.320585$ \\
4 & $-55.498162$ & $49.999948$ & $35.708082$ & $-19.790081$ & $-30.209867$ & $0.395802$ \\
5 & $-71.607340$ & $49.999979$ & $48.689058$ & $-22.918282$ & $-27.081697$ & $0.458366$ \\
6 & $-88.063795$ & $49.999991$ & $62.527768$ & $-25.536028$ & $-24.463964$ & $0.510721$ \\
\hline
\end{tabular}
\end{table*}

As said earlier, we verified the first-law relation
$W_I+Q_M+W_{II}+Q_T=0$ throughout the range of $C_2$ considered
with the converged truncation $N=60$, $N_L=24$. Over the six rows of Table~\ref{tab:baseline_ISW}, the maximum absolute
residual is $\delta_{\rm FL}^{\max}\simeq4.4\times10^{-7}$,
a relative precision of order $10^{-8}$ with respect to the characteristic measurement-energy scale
$Q_M\simeq50$, compared with $\delta_{\rm FL}^{\max}\simeq3.93\times10^{-3}$ for the $N_L=12$ truncation. Over the full sweeps of Figs.~\ref{fig:WI versus C2}--\ref{fig:eta_nm versus C2} the residual remains below $10^{-5}$. Together with the agreement of $Q_M$ with the exact result, this confirms the stability of the enlarged truncation.

\subsection{Constrained search at fixed temperature}
\label{sec:grid}
We now go beyond the one-parameter sweep and perform a reproducible grid search over the remaining controls at the bath temperature $\beta=0.2$. In units $\hbar=m=L=1$, the sampled domain is $C_1\in\{0,1,3\}$, $C_2-C_1\in\{1,3,5\}$, $k\in\{1,2,3,4\}$, and $\sigma/L\in\{0.1,0.2,0.3\}$, that is, 108 cycles. Every candidate was required to satisfy $W_{\rm cyc}<0$, $Q_T<0$, and $|Q_M^{(N_L)}-Q_M^{\rm exact}|<10^{-5}$, where $Q_M^{(N_L)}$ is the projected heat of Eq.~\eqref{eq:35} and $Q_M^{\rm exact}=\hbar^2/(8m\sigma^2)$. We used $N=80$ sine-basis states and $N_L=60$ thermodynamic levels, and evaluated the Gaussian kernel by 220-point Gauss--Legendre quadrature. Of the 108 candidates, 65 are admissible.

The best sampled configuration has $C_1=0$, $C_2=5$, $k=2$, and $\sigma/L=0.3$, with $\eta_{\rm wm}=0.70867$, $W_{\rm cyc}=-0.98426$, $Q_M=1.38889$, and $Q_T=-0.40463$ (Table~\ref{tab:optimization}). The second spatial mode also gives the largest efficiency when the best admissible point of each mode is compared, followed by $k=3$ ($0.62854$) and $k=4$ ($0.62304$). The first mode reaches only $0.02754$, consistent with Eq.~\eqref{eq:firstorder}: for odd $k$ no level is shifted at first order, and at fixed $C$ the first mode also has the smallest physical amplitude, $A=C\pi^2/2$. The admissibility filter rejects the $k=3$, $C_1=0$ cycles only marginally, with $|Q_M^{(N_L)}-Q_M^{\rm exact}|$ between $1.8\times10^{-5}$ and $1.6\times10^{-4}$; admitting them would raise the best $k=3$ efficiency to $0.66841$, still below that of the second mode. The selection of $k=2$ is therefore not an artefact of the filter. The optimum lies on the upper boundary of the sampled $C_2-C_1$ and $\sigma/L$ ranges, so it is the best sampled point rather than an interior maximum. The trend along $C_2-C_1$ continues beyond the grid: Sec.~\ref{sec:matched} shows that a larger amplitude swing raises the $k=2$ efficiency to $0.81595$.

To compare with the formal rescaled-well reference of Eq.~\eqref{eq:scaled_bound}, we define the equivalent uniform rescaling factor
\begin{equation}
a_{\rm eff}\equiv\frac{1}{1-\eta_{\rm wm}}
=\left(\sum_{n>m}\omega_{nm}\frac{g^i_{nm}}{g^f_{nm}}\right)^{-1},
\label{eq:aeff}
\end{equation}
which follows from Eq.~\eqref{eq:paircriterion} and is the factor $a$ for which $H_f=aH_i$ would give the same efficiency. By Eq.~\eqref{eq:advantagecriterion}, a modulated medium exceeds a uniform reference $a$ if and only if $a_{\rm eff}>a$. The best grid point has $a_{\rm eff}=3.43$; it lies $0.04133$ below the round reference $a=4$, but above any uniform reference with $a<3.43$.

\begin{table}[t]
\caption{Constrained four-parameter search at $\beta=0.2$ and the formal rescaled-well reference. Upper part: best admissible point and the reference of Eq.~\eqref{eq:scaled_bound}; $a_{\rm eff}$ is defined in Eq.~\eqref{eq:aeff} and $\Delta\eta=\eta_{\rm wm}-\eta_{\rm wm}^{(a)}$. Lower part: best admissible point for each spatial mode. Calculations use $N=80$, $N_L=60$, 220-point quadrature, and $\hbar=m=L=1$.}
\label{tab:optimization}
\centering
\begin{tabular}{lcc}
\hline
Quantity & Modulated well & Rescaled well \\
\hline
Controls $(C_1,C_2,k,\sigma/L)$ & $(0,5,2,0.3)$ & $a=4$ \\
$\eta_{\rm wm}$ & $0.70867$ & $0.75000$ \\
$W_{\rm cyc}$ & $-0.98426$ & analytic \\
$Q_M$ & $1.38889$ & analytic \\
$Q_T$ & $-0.40463$ & analytic \\
$a_{\rm eff}$ & $3.43$ & $4$ \\
$\Delta\eta$ & $-0.04133$ & $0$ \\
\hline
\end{tabular}

\vspace{3mm}
\begin{tabular}{ccc}
\hline
$k$ & $(C_1,C_2,\sigma/L)$ & $\eta_{\rm wm}$ \\
\hline
1 & $(0,1,0.3)$ & $0.02754$ \\
2 & $(0,5,0.3)$ & $0.70867$ \\
3 & $(1,6,0.3)$ & $0.62854$ \\
4 & $(1,6,0.1)$ & $0.62304$ \\
\hline
\end{tabular}
\end{table}

\paragraph{Choice of measurement resolution.} Within the grid, the efficiency of the best configuration $(C_1,C_2,k)=(0,5,2)$ increases as the measurement becomes weaker: $\eta_{\rm wm}=0.63681$, $0.69724$, and $0.70867$ for $\sigma/L=0.1$, $0.2$, and $0.3$, respectively, while the same configuration at the strong resolution $\sigma=0.05$ gives $0.45837$ (Table~\ref{tab:baseline_ISW}). A sharper measurement injects more energy, $Q_M\propto\sigma^{-2}$, but distributes it over transitions to higher levels: the fraction of the measurement-energy weight carried by transitions into levels $n\geq4$ falls from $0.225$ at $\sigma/L=0.1$ to $0.022$ at $\sigma/L=0.3$. These levels are only weakly shifted by the modulation (Fig.~\ref{fig:Energy Spectrum vs C}), so their gap ratios $g^i_{nm}/g^f_{nm}$ are closer to unity and, by Eq.~\eqref{eq:paircriterion}, a smaller fraction of the input is converted into work. The weighted gap ratio accordingly decreases from $0.363$ to $0.291$ over the same range. The moderate resolution $\sigma/L=0.3$ is therefore the most efficient value in the sampled range. The trend continues beyond the grid, but saturates: for the same configuration, $\eta_{\rm wm}=0.71449$, $0.71693$, and $0.71754$ at $\sigma/L=0.5$, $1$, and $2$, while the extracted work falls approximately as $\sigma^{-2}$, from $0.98426$ at $\sigma/L=0.3$ to $0.02242$ at $\sigma/L=2$. Weaker measurement therefore trades a marginal gain in conversion efficiency for a large loss of work per cycle, and $\sigma/L=0.3$ is a compromise between the two rather than an efficiency optimum. It is also the numerically most controlled one. Because the measurement populates few levels, the projected channel reproduces $Q_M^{\rm exact}$ to $3.5\times10^{-8}$ at the best point, which meets the absolute tolerance $10^{-5}$ of Sec.~\ref{Convergence  Test}, and the coherent propagation of Sec.~\ref{sec:finitecycles} is converged at $N=48$. Finally, $\sigma/L=0.3$ corresponds to a position resolution of $30\,\mathrm{nm}$ in the parameterization of Sec.~\ref{sec:experiment}. We therefore fix $\sigma/L=0.3$ in Secs.~\ref{sec:robust}--\ref{sec:experiment}. The efficiencies reported below depend on this choice; the $\sigma=0.05$ results of Figs.~\ref{fig:WI versus C2}--\ref{fig:eta_nm versus C2} illustrate the same qualitative trends in the strong-measurement regime.

\subsection{Robustness and adiabaticity}
\label{sec:robust}
Local perturbations around the best sampled point were used to assess static robustness. Changing $C_1$ by $+0.1$, $C_2$ by $\pm0.1$, $\sigma/L$ by $\pm0.005$, or $C_1$ and $C_2$ simultaneously by $+0.1$ kept the system in the engine regime. The efficiency remained between $0.69707$ and $0.71197$, a maximum absolute change of $1.16\times10^{-2}$, while the extracted-work magnitude changed by at most $3.32\times10^{-2}$. The largest change arises from $C_1\to0.1$, which replaces the undeformed initial well by a weakly modulated one. The best sampled point is therefore not an isolated numerical feature of the grid.

For a finite ramp $C(t)$ of duration $\tau$, let $g_{mn}(C)=E_m(C)-E_n(C)$ and use the Hellmann--Feynman relation $\langle m|\partial_C H|n\rangle$~\cite{Hellmann1937,Feynman1939}. A commonly used local adiabaticity diagnostic is~\cite{Jansen2007JMP}
\begin{equation}
\epsilon_{\rm ad}=\max_{t,m\ne n}
\frac{\hbar|\dot C(t)|\,|\langle m(C)|\partial_C H|n(C)\rangle|}
{|g_{mn}(C)|^2}\ll1.
\label{eq:adiabatic_parameter}
\end{equation}
The local ratio alone is not a general error bound: accumulated transitions, endpoint smoothness, and the relevant gaps must also be checked. We therefore propagate the finite-time cycles explicitly in Sec.~\ref{sec:finitecycles} rather than infer their performance from this ratio. In an experiment, the protocol should record the minimum relevant gap along each ramp, increase $\tau$ until the work changes by less than the target tolerance, and include dephasing and relaxation through a master equation when $\tau$ is no longer short compared with the environmental coherence and relaxation times. This turns the quasistatic assumption into an experimentally testable convergence condition.

\subsection{Equal-amplitude comparison and transition mechanism}
\label{sec:matched}
At fixed $C$, the physical amplitude of the modulation grows as $k^2$, so the grid of Sec.~\ref{sec:grid} compares spatial modes at different amplitudes. To separate the effect of the spatial profile, we write the local-potential control as $V_k(x,t)=A(t)\cos(k\pi x/L)$, with $A=Ck^2\pi^2/(2L^2)$, and fix $\hbar=m=L=1$, $\beta=0.2$, $\sigma/L=0.3$, $A_1=0$, and $A_2=45\pi^2/2\simeq222.0661$. All media then have the same initial Hamiltonian and Gibbs state, the same maximum amplitude and amplitude swing, and the same continuum measurement input $Q_M^{\rm exact}=25/18$. Their spatial profiles differ, while $k$ remains fixed during each cycle. Equal amplitude does not match spatial gradients, which grow with $k$, nor actuator resolution or hardware dissipation, and we make no claim about those resources.

\begin{table}[t]
\centering
\caption{Quasistatic equal-amplitude comparison at $\beta=0.2$, $\sigma/L=0.3$, and $A_2=45\pi^2/2$, computed with $N=80$, $N_L=60$, and 220-point quadrature. The conversion ratio uses the exact continuum measurement input, and $a_{\rm eff}$ is defined in Eq.~\eqref{eq:aeff}. Negative extracted work denotes work consumption; the corresponding negative ratio is not an engine efficiency.}
\begin{tabular}{ccccc}\hline
$k$ & $C_2=45/k^2$ & $W_{\rm out}$ & $W_{\rm out}/Q_M^{\rm exact}$ & $a_{\rm eff}$\\\hline
1 & 45.0000 & $1.086082$ & $0.781979$ & $4.59$ \\
2 & 11.2500 & $1.133265$ & $0.815951$ & $5.43$ \\
3 & 5.0000 & $0.829955$ & $0.597568$ & $2.48$ \\
4 & 2.8125 & $-1.027921$ & $-0.740103$ & -- \\
\hline\end{tabular}
\label{tab:matched}
\end{table}

Table~\ref{tab:matched} shows that the second spatial mode remains the most efficient under the equal-amplitude constraint, with $\eta_{\rm wm}=0.81595$, followed by the first ($0.78198$) and the third ($0.59757$) modes. The ranking obtained at fixed $C$ in Sec.~\ref{sec:grid} is therefore confirmed at fixed physical amplitude. Increasing the swing from $A_2=10\pi^2$, the best grid point, to $A_2=45\pi^2/2$ raises the $k=2$ efficiency from $0.70867$ to $0.81595$. In terms of Eq.~\eqref{eq:advantagecriterion}, the first and second modes exceed the formal reference $a=4$, whereas the third does not. The fourth mode consumes work at this amplitude, so spectral tunability alone is not sufficient for engine operation.

The pairwise decomposition of Eq.~\eqref{eq:paircriterion} identifies the transitions responsible for these differences. For $k=2$, the single transition $(n,m)=(2,1)$ carries $0.85862$ of the measurement-energy weight, with gap ratio $g^i_{21}/g^f_{21}=0.16749$, so the modulation widens the dominant gap by a factor of about six. The next transitions, $(3,2)$ and $(3,1)$, carry weights $0.08829$ and $0.04107$ with gap ratios $0.29845$ and $0.23078$. These three transitions contribute $0.17964$ to the weighted ratio, and the remaining $1.2\%$ of the weight contributes $0.00441$, giving the weighted ratio $0.18405$ and $\eta_{\rm wm}=0.81595$. In line with Eq.~\eqref{eq:firstorder}, the dominant transition is the one whose gap opens already at first order in the modulation. For $k=3$, the dominant transitions are $(3,1)$ and $(2,1)$, with weights $0.61128$ and $0.29003$ and gap ratios $0.30772$ and $0.11552$. Together they contribute only $0.22161$ to the weighted ratio. The remaining $0.09869$ of the weight contributes $0.18081$, an average gap ratio of about $1.8$, so at least one of these minor transitions has $g^i_{nm}>g^f_{nm}$ and consumes work. This raises the weighted ratio to $0.40242$.

The work consumption at $k=4$ has a simple origin, already visible at first order: Eq.~\eqref{eq:firstorder} lowers the first excited level alone and so narrows $g_{21}$. The profile $\cos(4\pi x/L)$ has two interior minima, at $x=L/4$ and $3L/4$, so at $A_2\simeq222$ the two lowest levels form a tunnelling doublet with $g^f_{21}=6.30\times10^{-2}$, compared with $g^i_{21}=3\pi^2/2\simeq14.80$. The measurement does not resolve the two wells well and transfers population from the ground state to its doublet partner with $T_{21}=0.14335$. This transfer costs almost no energy in $H_f$, so the $(2,1)$ transition carries only $5.86\times10^{-3}$ of the measurement-energy weight. On the return stroke, however, the transferred population must be restored across the full initial gap $g^i_{21}$, and Eq.~\eqref{eq:paircriterion} assigns this transition a gap ratio of about $235$. Its contribution to the extracted work, $J_{21}(g^f_{21}-g^i_{21})\simeq-1.905$, outweighs the positive contribution $0.877$ of all other transitions and yields $W_{\rm out}=-1.028$. This penalty depends on the measurement resolution. At the same amplitude, a sharper measurement that resolves the two minima restores engine operation: $W_{\rm out}/Q_M^{\rm exact}=0.181$ at $\sigma/L=0.1$, whereas the cycle consumes work at $\sigma/L=0.15$ and $0.2$. The best grid point for $k=4$ (Table~\ref{tab:optimization}) is likewise obtained at $\sigma/L=0.1$. Spatial profiles that create nearly degenerate low-lying levels are therefore unfavourable for measurement-fueled work extraction when the measurement cannot resolve the corresponding minima.

For the equal-amplitude calculation, increasing $N$ from 48 to 64 to 80 changes $W_{\rm out}$ by less than $2\times10^{-8}$ for every $k$, and changing the quadrature from 160 to 220 to 320 points changes it by less than $3\times10^{-11}$. The projected heat converges more slowly: its deviation from $Q_M^{\rm exact}$ is $1.2\times10^{-4}$ for $k=1$, $1.8\times10^{-5}$ for $k=3$, and below $10^{-6}$ for $k=2$ and $4$. We therefore quote conversion ratios with respect to $Q_M^{\rm exact}$ and retain the projected heat, trace loss, and pair-weight normalization as separate diagnostics.

\subsection{Coherent finite-time cycles at a common amplitude budget}
\label{sec:finitecycles}
We now relax the quasistatic assumption at the same amplitude budget, $\beta=0.2$, and $\sigma/L=0.3$. Finite-time unitary strokes in measurement-based Otto engines have previously been analysed for coupled spins~\cite{PurkaitBiswas2023PRE}. Both work strokes have duration $\tau$. The outward ramp is $A(t)=A_2[3u^2-2u^3]$, $u=t/\tau$, and the return ramp uses $A_2-A(t)$. The endpoint slopes vanish, and the maximum amplitude slew is $3A_2/(2\tau)$ for every spatial mode. We solve $i\hbar\dot U=H_k(t)U$ with a product of exact midpoint-Hamiltonian exponentials. The initial Gibbs state evolves to $\rho_f=U_+\rho_iU_+^\dagger$, the full Gaussian channel gives $\rho_M=\mathcal M_\sigma(\rho_f)$, and the return stroke gives $\rho_r=U_-\rho_MU_-^\dagger$. In general $U_-$ is not $U_+^\dagger$, because reversing the schedule does not reverse Schr\"odinger time evolution. Measurement-generated coherences are retained. The stroke energies are
\begin{align}
W_I&=\Tr(H_f\rho_f)-\Tr(H_i\rho_i),\label{eq:ftWI}\\
Q_M&=\Tr[H_f(\rho_M-\rho_f)],\label{eq:ftQM}\\
W_{II}&=\Tr(H_i\rho_r)-\Tr(H_f\rho_M),\label{eq:ftWII}\\
Q_T&=\Tr[H_i(\rho_i-\rho_r)].\label{eq:ftQT}
\end{align}
These energy differences close the first law algebraically, so their residual is a coding consistency check rather than an independent convergence estimate. The exact continuum $Q_M$ remains state independent for the finite-time input, and we use it for the conversion ratios below.

The sudden limit provides an exact benchmark. For $\tau\to0$ the state does not evolve during either ramp, so $W_I=A_2\langle\cos(k\pi\hat x/L)\rangle_{\rho_i}$ and $W_{II}=-A_2\langle\cos(k\pi\hat x/L)\rangle_{\rho_M}$. Because the Gaussian channel leaves the position density unchanged, the two expectation values coincide and $W_{\rm out}\to0$ for every $k$, with $Q_T\to-Q_M$. The numerical results reproduce this limit: for $\tau\leq3\times10^{-3}$, $|W_{\rm out}|$ scales as $\tau^2$, with fitted exponents between $1.98$ and $2.00$, and at $\tau=10^{-3}$ it ranges from $0.18$ for $k=1$ to $1.94$ for $k=4$.

\begin{table}[t]
\centering
\caption{Finite-time work and continuum-input conversion ratios for equal-amplitude smooth ramps at $\beta=0.2$ and $\sigma/L=0.3$. Values use $N=64$, 4096 midpoint intervals per ramp, and 320 spatial quadrature points. Time is in units of $mL^2/\hbar$.}
\begin{tabular}{cccc}\hline
$k$ & $\tau$ & $W_{\rm out}$ & $W_{\rm out}/Q_M^{\rm exact}$\\\hline
1 & 1.0 & $-0.30145$ & $-0.21704$ \\
1 & 3.0 & $1.07379$ & $0.77313$ \\
2 & 1.0 & $1.12686$ & $0.81134$ \\
2 & 3.0 & $1.13266$ & $0.81551$ \\
3 & 1.0 & $0.13850$ & $0.09972$ \\
3 & 3.0 & $0.78136$ & $0.56258$ \\
4 & 1.0 & $-1.02035$ & $-0.73465$ \\
4 & 3.0 & $-1.03303$ & $-0.74378$ \\
\hline\end{tabular}\label{tab:finite}
\end{table}

\begin{figure}[t]\centering
\includegraphics[width=1\linewidth]{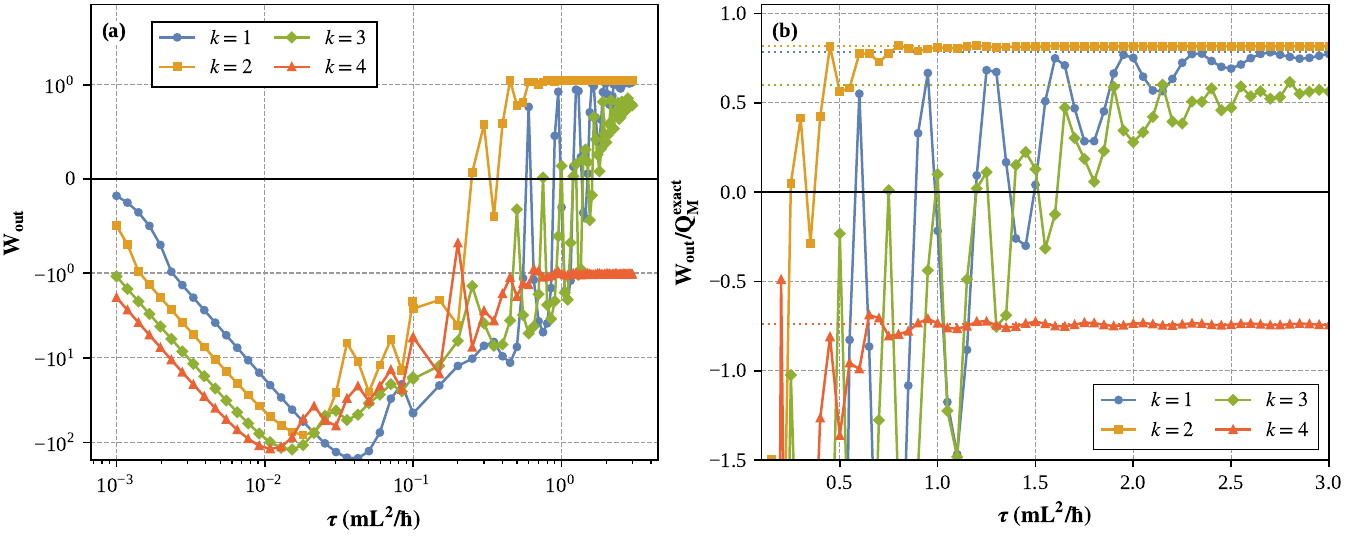}
\caption{Finite-time cycles at a common amplitude budget for $k=1$--$4$, with $\beta=0.2$, $\sigma/L=0.3$, $A_1=0$, and $A_2=45\pi^2/2$. (a) Extracted work $W_{\rm out}$ on a symmetric-logarithmic scale. (b) Continuum-input conversion ratio $W_{\rm out}/Q_M^{\rm exact}$ for $\tau\geq0.1$ on a linear scale; dotted lines show the quasistatic values of Table~\ref{tab:matched}. The curves use 320 spatial quadrature points, with $N=64$ and 2048 midpoint intervals per ramp for $\tau<0.1$, and $N=48$, 1024 midpoint intervals and a spacing of $0.005$ for $\tau\geq0.1$. Negative values denote work consumption. The horizontal axis is the duration of one ramp in units of $mL^2/\hbar$; measurement and rethermalization durations are not included.}
\label{fig:finite_added}\end{figure}

Between these two limits, all modes consume large amounts of work at intermediate durations (Fig.~\ref{fig:finite_added}). The maximal consumption is about $155$ for $k=1$ at $\tau\simeq0.040$, $82$ for $k=2$ at $\tau\simeq0.018$, $121$ for $k=3$ at $\tau\simeq0.015$, and $119$ for $k=4$ at $\tau\simeq0.011$, many times the measurement input $Q_M^{\rm exact}=25/18$. In this short-ramp regime the ramps pump energy nonadiabatically and every mode operates as a work consumer, the quantum-friction losses discussed in Refs.~\cite{Rezek2006NJP,Plastina2014PRL}; for $\tau\lesssim0.018$ the first mode consumes the least. On leaving this regime, $W_{\rm out}$ oscillates rapidly about zero before settling, because the nonadiabatic excitation depends on the phase accumulated across the relevant gaps during each ramp [Fig.~\ref{fig:finite_added}(b)]. We therefore define the crossover $\tau^*$ as the duration beyond which $W_{\rm out}$ remains positive. A scan of $\tau\in[0.1,3]$ in steps of $0.005$, which resolves these oscillations, gives $0.380<\tau^*<0.385$ for $k=2$, $1.570<\tau^*<1.575$ for $k=1$, and $1.760<\tau^*<1.765$ for $k=3$, so the modes enter the engine regime in the order $k=2$, 1, 3. Before these crossovers the first and third modes produce work only in narrow windows, the first of which opens at $\tau\simeq0.48$ and $0.75$, respectively, before they drop back into consumption. The fourth mode consumes work at every duration studied.

Once in the engine regime, the second mode performs best. At $\tau=1$ its conversion ratio, $0.81134$, is already within $5\times10^{-3}$ of its quasistatic value, whereas the first mode still consumes work and the third converts only $0.09972$ of the input (Table~\ref{tab:finite}). At $\tau=3$ the first mode has overtaken the third, in line with the quasistatic ranking, but neither has reached its quasistatic value. A plausible origin of the fast convergence of the second mode is parity. For even $k$, the drive $\cos(k\pi x/L)$ is symmetric under $x\to L-x$, so $\langle m|\partial_AH|n\rangle$ vanishes between levels of opposite parity and the ramp cannot excite the ground state into the first excited level; for $k=2$ the nearest coupled level is $n=3$, whose gap starts at $4\pi^2\hbar^2/(mL^2)$ and grows with $A$. For odd $k$ the $1\leftrightarrow2$ coupling is allowed. The same selection rule protects the $k=4$ doublet from nonadiabatic mixing, which is consistent with its rapid approach to the quasistatic consumption of $-0.740$. Evaluating Eq.~\eqref{eq:adiabatic_parameter} along each ramp would test this interpretation quantitatively; we have not performed that analysis here.

The finite-time results are converged in both basis size and time step. Reducing $N$ from 64 to 48 changes $W_{\rm out}$ by less than $5\times10^{-8}$ at $\tau=0.01$, $0.042$, $1$, and $3$ for every $k$, so the large short-ramp consumption is not a truncation artefact. Doubling the number of midpoint intervals from 2048 to 4096 changes $W_{\rm out}$ by less than $7\times10^{-6}$ at $\tau=1$ and $3$. The fine scan used to locate $\tau^*$ ($N=48$, 1024 intervals) differs from these converged values by about $4\times10^{-5}$ at $\tau=1$, far below the magnitude of $W_{\rm out}$ near the crossovers. No finite measurement duration, environmental relaxation, actuator dissipation, or thermalization-time model is included. Therefore $W_{\rm out}/(2\tau)$ would only be a work-stroke rate, not a complete-device power. These simulations test finite-time unitary work extraction within the ideal measurement cycle.

\subsection{Experimentally plausible parameterization}
\label{sec:experiment}
A candidate Hamiltonian emulator is a gate-defined semiconductor quantum wire or an optical box trap with a programmable standing-wave modulation~\cite{Gaunt2013PRL}; see also Ref.~\cite{Navon2021NatPhys}. For a GaAs electron with effective mass $m^*=0.067m_e$~\cite{Vurgaftman2001JAP} and $L=100\,\mathrm{nm}$, the energy scale $E_0=\hbar^2\pi^2/(2m^*L^2)$ is approximately $0.56\,\mathrm{meV}$ and the time unit is $m^*L^2/\hbar\simeq5.8\,\mathrm{ps}$. The choice $\beta=0.2$, that is, $\beta E_0\simeq0.99$, corresponds to $T\simeq6.6\,\mathrm{K}$, and $\sigma/L=0.3$ corresponds to a $30\,\mathrm{nm}$ position resolution. The best grid point, $(C_2,k)=(5,2)$, corresponds to a modulation amplitude $C_2k^2E_0\simeq11\,\mathrm{meV}$, and the equal-amplitude budget $A_2=45E_0$ to about $25\,\mathrm{meV}$. For $k=2$, the cycle produces work at all ramp durations above about $2.2\,\mathrm{ps}$, and the quasistatic efficiency is essentially reached at $\tau\simeq6\,\mathrm{ps}$. These values are order-of-magnitude targets rather than a device specification.

The four strokes may be implemented by slowly changing gate or optical-lattice amplitudes, applying an unrecorded weak position measurement, reversing the control ramp, and allowing rethermalization. A viable experiment requires (i) a ramp duration satisfying Eq.~\eqref{eq:adiabatic_parameter}, (ii) a measurement duration short compared with unwanted relaxation but compatible with the detector bandwidth, (iii) confinement and modulation energies exceeding disorder and linewidth broadening, and (iv) independent calorimetric or spectroscopic calibration of the measurement energy. Circuit implementations already demonstrate measurement-fueled operation~\cite{Dassonneville2026PRResearch}, while ultracold-gas engines establish controlled confinement and thermodynamic strokes~\cite{Koch2023Nature}; either platform could emulate the dimensionless Hamiltonian without reproducing the semiconductor numbers literally.

\section{Conclusions}
\label{Conclusion and Discussion}

We have studied a particle in a hard-wall well with a sinusoidally modulated bottom as the working medium of a single-bath, measurement-driven quantum engine. The analysis rests on the distinction between the energy supplied by the measurement and the energy converted by the medium. In complete space, the nonselective Gaussian measurement injects $Q_M=\hbar^2/(8m\sigma^2)$, independent of the modulation and of the premeasurement state. In contrast, the cycle work, Eq.~\eqref{eq:levelwork}, is set by the correlation between the measurement-induced population redistribution and the level shifts generated by the control. The modulation, therefore, does not increase the energy input; it shapes the level-dependent gap changes that determine how much of that input is recovered as work.

For arbitrary integer $k$, the Dirichlet sine basis gives an exact sparse representation of the Hamiltonian, consisting of $n\leftrightarrow n\pm k$ couplings and a low-index boundary-reflection term; for $k=1$ it reduces to the Mathieu recurrence and reproduces the spectrum of Ref.~\cite{AlhaidariBahlouli2008}. Writing the quasistatic efficiency as a measurement-weighted average of pairwise gap ratios, Eq.~\eqref{eq:paircriterion}, identifies the transitions that control conversion and yields a necessary and sufficient criterion, Eq.~\eqref{eq:advantagecriterion}, for comparison with a uniformly rescaled spectrum, conveniently expressed through the equivalent rescaling factor $a_{\rm eff}$.

At fixed bath temperature, $\beta=0.2$, the second spatial mode is the preferred working medium in every quasistatic comparison we have made, and in the finite-time cycles once they enter the engine regime. It gives the best point of the four-parameter grid, $\eta_{\rm wm}\simeq0.709$, and remains best when the potential amplitude, mass, well width, temperature, and measurement resolution are matched across modes, with $\eta_{\rm wm}\simeq0.816$ against $0.782$ and $0.598$ for the first and third modes. Its advantage originates in a single dominant transition whose gap the modulation widens about sixfold. At this resolution the fourth mode consumes work, because its two interior minima produce a nearly degenerate ground doublet into which the measurement transfers population at almost no cost, while the return stroke pays the full initial gap; a sharper measurement that resolves the two minima restores engine operation. Within the sampled range, a weaker measurement converts a larger fraction of its smaller energy input, because it concentrates the input on low-lying transitions that the modulation affects most.

Coherent finite-time cycles with smooth ramps approach the exact sudden limit of zero work as $\tau^2$, consume many times the measurement input at intermediate durations, and enter the engine regime at mode-dependent crossover durations. The second mode has the shortest crossover, $\tau^*\simeq0.38\,mL^2/\hbar$, about four times shorter than those of the first and third modes, and is already within $5\times10^{-3}$ of its quasistatic efficiency at $\tau=mL^2/\hbar$, consistent with a parity selection rule that forbids nonadiabatic excitation of the first excited level for even $k$.

These efficiencies refer to an ideal working medium with instantaneous measurement and complete rethermalization. They exclude the energetic and entropic costs of implementing, reading, and resetting the measurement apparatus and are therefore not device efficiencies. A complete device analysis should combine a specified ramp, open-system dynamics, detector energetics, and experimentally calibrated control bounds.

\begin{acknowledgments}
This research was funded by Khalifa University of Science and Technology through Project ID KU-INT-RIG-2024-8474000739.
\end{acknowledgments}

\section*{Data Availability}

The data supporting the findings of this study are available from the corresponding author upon reasonable request.

\section*{Conflict of Interest}
The authors declare no conflicts of interest.

\appendix
\section{Exact complete-space energy injected by the Gaussian measurement}
\label{app:exactQM}

For completeness, we rederive the established result of Ref.~\cite{Yi2017PRE}, Eq.~(21), quoted here as Eq.~\eqref{eq:36}.
 In the position representation the nonselective map multiplies the density kernel by
\begin{equation}
g(x-x')=\exp\!\left[-\frac{(x-x')^2}{8\sigma^2}\right].
\end{equation}
Because $g(0)=1$, the position probability density and hence the expectation of every local potential $V(\hat x)$ are unchanged. The kinetic energy can be written as
\begin{equation}
\langle K\rangle=-\frac{\hbar^2}{2m}
\int_0^L dx\,\left.\partial_x^2\rho(x,x')\right|_{x'=x}.
\end{equation}
At coincidence, $g'(0)=0$ and $g''(0)=-1/(4\sigma^2)$. Applying the second derivative to $g(x-x')\rho(x,x')$, subtracting the premeasurement kinetic energy, and using $\int_0^L\rho(x,x)\,dx=1$ gives
\begin{equation}
\Delta\langle K\rangle
=-\frac{\hbar^2}{2m}g''(0)
=\frac{\hbar^2}{8m\sigma^2}.
\end{equation}
Thus $Q_M$ is independent of the modulation and of the normalized premeasurement state, provided that the state lies in the Hamiltonian domain and has finite kinetic energy. A finite energy-level truncation does not preserve this identity exactly because the measurement transfers probability to omitted high-energy states.

\end{document}